\documentclass[lettersize,journal]{IEEEtran}

\usepackage{array}
\usepackage[caption=false,font=normalsize,labelfont=sf,textfont=sf]{subfig}

\usepackage{amsmath,amssymb,amsfonts}
\usepackage{mathtools}
\usepackage{bm}
\usepackage{amsthm}

\usepackage{graphicx}

\usepackage{booktabs}
\usepackage{threeparttable}
\usepackage{tabularx}
\usepackage{multirow}
\usepackage{longtable}
\usepackage{tablefootnote}
\usepackage{float}
\usepackage{lscape}
\usepackage{xcolor,colortbl}
\usepackage{wrapfig}
\usepackage{stfloats}
\usepackage{placeins}
\usepackage{algorithm}
\usepackage[noend]{algpseudocode}
\usepackage{algcompatible}

\usepackage{textcomp}
\usepackage{xspace}
\usepackage{pifont}
\usepackage{calc}
\usepackage{fancyhdr}
\usepackage[shortlabels]{enumitem}
\setlist{nosep}
\usepackage{url}
\usepackage{varioref}
\usepackage{tikz}
\usepackage{pgfgantt}
\usepackage[normalem]{ulem}  
\usepackage{lipsum}          
\usepackage{ulem}
\usepackage{xcolor}
\usepackage{times}

\usepackage{amsmath,amssymb,amsfonts}
\usepackage{graphicx}
\usepackage{textcomp}
\usepackage{xcolor}
\usepackage{multirow}
\usepackage{bm}
\usepackage{enumerate}
\usepackage{threeparttable}
\usepackage{float}
\usepackage{caption}
\usepackage{mathtools}
\usepackage{pgfgantt}
\usepackage{tablefootnote}
\usepackage{threeparttable}

\usepackage{graphicx}
\usepackage{placeins}
\usepackage[normalem]{ulem}
\usepackage{latexsym}
\usepackage{caption}
\usepackage{amsmath}
\usepackage{amssymb}
\usepackage{wrapfig}
\usepackage{lscape}
\usepackage{float}
\usepackage{xcolor,colortbl}
\usepackage{times}
\usepackage{stfloats}
\usepackage{multirow}
\usepackage{enumerate}
\usepackage{xspace}
\usepackage{calc}
\usepackage{fancyhdr}
\usepackage[shortlabels]{enumitem}
\usepackage{graphicx}
\usepackage{varioref}
\usepackage{lipsum}
\usepackage{url}
\usepackage{tikz}
\usepackage{booktabs}
\usepackage{algorithm}
\usepackage{algcompatible}
\usepackage[noend]{algpseudocode}

\usepackage{amsthm}
\usepackage{multirow}
\usepackage{longtable}
\usepackage{graphicx}
\usepackage{verbatim}
\newcommand{\algrule}[1][.2pt]{\par\vskip.5\baselineskip\hrule height #1\par\vskip.5\baselineskip}
{\bfseries}{\rmfamily}
\newtheorem{mylemma}{Lemma}{\bfseries}{\rmfamily}
\newtheorem{definition}{Definition}
\usepackage{textcomp}
\usepackage{bm}
\usepackage{threeparttable}
\usepackage{soul}
\usepackage{arydshln}
\usepackage{makecell}
\usepackage{tikz}
\usepackage{colortbl} 
\usetikzlibrary{patterns}
\usepackage[normalem]{ulem} 
\usepackage{hyperref}
\usepackage{amssymb}
\usepackage{pifont}   
\newcommand{\xmark}{\text{\ding{55}}}
\newcommand{\cmark}{\text{\ding{51}}}

\newcommand{\okeygen}{\ensuremath {\texttt{OKeyGen}}}
\newcommand{\ukeygen}{\ensuremath {\texttt{UKeyGen}}}
\newcommand{\issue}{\ensuremath {\texttt{Issue}}}

\newcommand{\cred}{\ensuremath {\texttt{cred}}}

\newcommand{\credprove}{\ensuremath {\texttt{CredProve}}}
\newcommand{\credverify}{\ensuremath {\texttt{CredVerify}}}

\newcommand{\as}{\ensuremath {\leftarrow}{\xspace}}

\newcommand{\hb}{\ensuremath {\texttt{HB}{\xspace}}}

\newcommand{\psd}{\ensuremath {\texttt{PSD}}}

\newcommand{\ap}{\ensuremath {\texttt{AP}}}
\newcommand{\id}{\ensuremath {\texttt{ID}}}

\newcommand{\su}{\ensuremath {\texttt{SU}}}

\newcommand{\keygen}{\ensuremath {\texttt{KeyGen}{\xspace}}}
\newcommand{\verify}{\ensuremath {\texttt{Verify}{\xspace}}}
\newcommand{\sign}{\ensuremath {\texttt{Sign}{\xspace}}}

\newcommand{\asrandom}{\ensuremath{\stackrel{\$}{\leftarrow}}}

\newcommand{\sk}{\ensuremath {\mathit{sk}}{\xspace}}

\newcommand{\pk}{\ensuremath {\mathit{PK}}{\xspace}}

\newcommand{\db}{\ensuremath {\texttt{DB}}}

\newcommand{\mldsa}{\ensuremath {\texttt{ML-DSA}{\xspace}}}

\newcommand{\tw}{\ensuremath {\texttt{TW}}}

\newcommand{\ch}{\ensuremath {\texttt{Ch}}}

\newcommand{\query}{\ensuremath {\texttt{Query}{\xspace}}}
\newcommand{\tagg}{\ensuremath {\texttt{Tag}{\xspace}}}

\newcommand{\respond}{\ensuremath {\texttt{Respond}{\xspace}}}

\newcommand{\setup}{\ensuremath{\texttt{Setup}{\xspace}}}

\newcommand{\gen}{\ensuremath {\texttt{Gen}{\xspace}}}

\newcommand{\pol}{\ensuremath {\texttt{PoL}{\xspace}}}

\newcommand{\squarenum}[1]{%
  \tikz[baseline=(char.base)]\node[
    shape=rectangle,
    draw=blue,
    fill=black,
    text=white,
    inner sep=2pt,
    rounded corners=2pt,
    scale=0.8
  ] (char) {\sffamily\bfseries\small #1};%
}

\theoremstyle{thmstyleone}%
\newtheorem{theorem}{Theorem}
\theoremstyle{thmstyletwo}%

\theoremstyle{thmstylethree}%

 \newcommand{\sparq}{\ensuremath {\texttt{SPARQ}}}
 \newcommand{\ci}{\ensuremath {\texttt{CI}}}

  \newcommand{\sampleshift}{\ensuremath{\texttt{SampleShift}}\xspace}
  \newcommand{\registerpu}{\ensuremath{\texttt{RegisterPU}}\xspace}

  \newcommand{\polreq}{\ensuremath{\texttt{PoLReq}}\xspace}
  \newcommand{\polgen}{\ensuremath{\texttt{PoLGen}}\xspace}
  \newcommand{\verifyquery}{\ensuremath{\texttt{VerifyQuery}}\xspace}
  \newcommand{\heartbeat}{\ensuremath{\texttt{Heartbeat}}\xspace}
  \newcommand{\hbverify}{\ensuremath{\texttt{HBVerify}}\xspace}
  \newcommand{\relinquish}{\ensuremath{\texttt{Relinquish}}\xspace}
  \newcommand{\range}{\ensuremath{\texttt{Range}}\xspace}
  \newcommand{\grant}{\ensuremath{\texttt{Grant}}\xspace}

\newcommand{\owner}{\ensuremath{\texttt{Owner}}\xspace}
\newcommand{\accept}{\ensuremath{\texttt{Accept}}\xspace}

\newtheorem{appdef}{Definition}

\begin{document}

\title{SPARQ: Post-Quantum Location-Attested Spectrum Access with Bilateral Privacy for Database-Driven Cognitive Radio Networks}


\author{ 
\IEEEauthorblockN{Saleh Darzi\IEEEauthorrefmark{1},
                   Gökcan Cantali\IEEEauthorrefmark{2}, 
                   Dina Abdelhadi\IEEEauthorrefmark{3},  
                   Attila Altay Yavuz\IEEEauthorrefmark{1}, 
                   and Gürkan Gür\IEEEauthorrefmark{3}}
\thanks{\IEEEauthorrefmark{1}Saleh Darzi and Attila Altay Yavuz are with the Bellini College of AI, Cybersecurity and Computing, University of South Florida; Email: salehdarzi@usf.edu; attilaayavuz@usf.edu}
\thanks{\IEEEauthorrefmark{2}Gökcan Cantali is with the Zurich University of Applied Sciences (ZHAW) and University of Zurich (UZH), Email:canl@zhaw.ch}
\thanks{\IEEEauthorrefmark{3}Dina Abdelhadi and Gürkan Gür are with the Zurich University of Applied Sciences (ZHAW), Email:abdh@zhaw.ch; gurkan.gur@zhaw.ch}
}




\maketitle

\begin{abstract}
\looseness-1 Database-driven cognitive radio networks (DB-CRNs) open licensed bands to secondary users (SUs) under the control of certified spectrum databases. The location and device data that each SU must report let the database track and profile it. The reported position is also asserted by the device, so a false report can obtain a grant the SU is not entitled to, or keep one after it has moved, causing interference with incumbents. With enough queries, an adversary can also recover the protected locations of primary users (PUs) from the granted power levels. Finally, the primitives behind existing protections do not resist a quantum computer, while spectrum infrastructure needs long-term security.  
We present SPARQ, a post-quantum spectrum access scheme that protects both SUs and PUs and provides location assurance within the message sequence and timers of the Citizens Broadband Radio Service (CBRS). An SU authenticates with a lattice-based anonymous credential that also proves an epoch tag, so each credential yields a bounded number of unlinkable queries per epoch. A certified access point attests the SU's presence with a standardized post-quantum signature, so the database never receives coordinates. PU records are released once through a seeded planar Laplace shift whose geo-indistinguishability bound does not depend on the number of queries. We prove these properties through game-based reductions and evaluate SPARQ through implementation and network simulation. A query costs about 42\% to 59\% less than prior post-quantum schemes, its location proof is over 400 times cheaper, and grant renewal adds negligible cost at the database.

\end{abstract}


\section{Introduction} \label{sec:introduction} 

The growth of wireless services, from mobile computing to large Internet of Things deployments and bandwidth-intensive applications, has put pressure on static spectrum allocation~\cite{agarwal2022survey}. Database-driven cognitive radio networks (DB-CRNs) answer this pressure by letting Secondary Users (SUs) transmit on licensed bands wherever and whenever the incumbents, the Primary Users (PUs), are not using them. Regulator-certified geolocation databases (DBs) decide each SU request from the location it reports, the PU records they hold, and the rules of the band. DB-CRNs are already in regulatory use: in the TV White Space bands, a device must consult a certified DB before transmitting~\cite{fcc_part15H,chen2015protocol}, and in the 3.5 GHz Citizens Broadband Radio Service (CBRS), Spectrum Access Systems admit devices, assign power, and keep grants alive through periodic heartbeats~\cite{agarwal2022survey,grissa2021anonymous,winnforum_sascbsd}.

The same mechanism that makes DB-CRNs work raises security and privacy problems. Regulation requires an SU to report its position, its device class, and its transmission parameters to the DB for every authorization, and because the DB sees every query, these reports expose the SU to tracking, profiling, and long-term activity inference even over an encrypted channel~\cite{jasim2021cognitive,shi2021challenges}. The position is asserted by the device, so a false report can obtain a grant the SU is not entitled to or keep one after it has moved, which causes interference with incumbents and disrupts the network~\cite{xin2016privacy,li2015privacy}. The PU records are themselves sensitive, since incumbents include radars and satellite earth stations, and an adversary that queries from several positions can recover a PU's location from the powers it is granted~\cite{zhang2017bilateral,li2018preserving}. Finally, the security primitives behind the existing protections do not resist a quantum computer, and spectrum infrastructure stays in service long enough for this to be a present concern~\cite{bavdekar2023post,darzi2024privacy}.  

\subsection{Prior Works and Open Problems} \label{subsec:priorworks}

\noindent \underline{\textit{(i) Anonymous and Location-Private Spectrum Queries:}} Two lines of work hide the SU's position from the DB. The first encrypts the query with homomorphic or proxy re-encryption~\cite{salama2019trading,salami2017location,li2018preserving}, at a cost that grows with the size of the DB. The second retrieves the answer with private information retrieval~\cite{troja2014leveraging,grissa2019location,grissa2019trustsas,darzi2024privacy}, which hides the record that is read but requires the DB to be replicated over non-colluding servers and gives the operator no way to limit how often a device queries. Schemes that hide the SU's identity instead authenticate it with pseudonyms or group signatures~\cite{li2015privacy,zeng2019efficient,darzi2025slap}. A refreshable pseudonym places no bound on the number of queries, while a fixed one links all queries of a device. Rate-limited tokens~\cite{kemmoe2026lattice} bound the use of credentials, but as a standalone primitive, they neither attest to where the holder is nor coordinate queries across several DBs. Location privacy and anonymity are rarely achieved together, and no scheme bounds the query rate of an anonymous SU while keeping its queries unlinkable.

\noindent \looseness-1 \underline{\textit{(ii) Privacy of PUs:}} PU records cover incumbents such as radars and satellite earth stations, and the DB answers reveal them: with enough queries, an SU can recover a PU's position from the powers it is granted, even though the PU's coordinates are never sent~\cite{li2015privacy,zhang2017bilateral}. The protections proposed so far perturb the records or the answers on the DB side~\cite{zhang2017bilateral,li2018preserving,liu2019dpavatar}, or encrypt both sides of the exchange~\cite{salami2017location,salama2019trading} at a cost that is impractical for per-query use. When the perturbation is drawn afresh for every answer, repeated queries average it out, and the privacy bounds of these mechanisms grow with the number of answers. A guarantee on the PU record that does not depend on how many times the DB is asked, and that holds against SUs that query strategically, is still missing.

\noindent \looseness-1 \underline{\textit{(iii) Location Assurance:}} Since the grant depends on the reported location, the DB needs evidence that the SU is where it claims. Some schemes obtain this evidence from a dedicated location-verification server~\cite{li2015privacy} or from trusted hardware on the device, neither of which DB-CRN deployments provide. Others let a nearby Access Point (AP) attest to the SU's presence~\cite{xin2016privacy,darzi2025slap,darzi2026qlap,darzi2026qpadl}. To keep the SU anonymous, these schemes sign the attestation with ring or group signatures, and the PQ ones use PQ ring signatures that are large and slow to generate~\cite{darzi2026qlap,darzi2026qpadl}. Thus, no existing proof of location is post-quantum, built from standardized primitives, cheap enough to renew as the SU moves, and able to bind the query to the AP's area without revealing the SU's position inside it.


\noindent\underline{\textit{(iv) Spectrum Access in the Post-Quantum Era:}} Most of the schemes above rely on factoring, discrete logarithms, or pairings, none of which resists a quantum computer~\cite{bavdekar2023post}. To our knowledge, only three privacy-preserving DB-CRN schemes are post-quantum from end to end~\cite{darzi2024privacy,darzi2026qlap,darzi2026qpadl}. They protect the SU with private information retrieval and PQ onion routing over replicated DBs, or with two lattice-based credential showings per query, and both approaches are costly: a query takes 1373.6~ms in PACDoSQ~\cite{darzi2024privacy} and 957.3~ms in QLAP~\cite{darzi2026qlap}, and in QPADL the onion-routing circuit alone takes about 300~ms before any retrieval or puzzle work~\cite{darzi2026qpadl}. Moreover, none of them protects the PU records.

\emph{Prior works address these problems in isolation; none provides SU anonymity, a bounded query rate, location assurance, PU privacy, and post-quantum security together within the DB-CRN architecture that regulators have deployed.}

\vspace{-2mm}
\subsection{Our Contributions} \label{subsec:contribution}
{\em We present $\sparq$ (Secure, Post-quantum, Anonymous, and Rate-limited spectrum Querying), a post-quantum spectrum access scheme for DB-CRNs that provides SU anonymity with a bounded query rate, location assurance without disclosing coordinates, and PU privacy with a bound independent of the number of queries, within the message sequence and timers of CBRS~\cite{winnforum_sascbsd,fcc_part96}. Our main contributions are as follows:}

$\bullet$ {\em \textbf{Anonymous Spectrum Access with a Bounded Query Rate:}} We build SU authentication on a lattice-based anonymous credential~\cite{argo2024practical} and extend its showing with an epoch tag, derived by learning with rounding~\cite{banerjee2012pseudorandom} from a secret hidden in the credential. The DB detects a reused tag, while tags of different epochs and indices remain unlinkable. Each credential therefore yields at most $k$ unlinkable queries per epoch, across several DBs and under collusion, with one credential showing per query. 


$\bullet$ {\em \textbf{Location Assurance without Coordinates:}} A certified AP attests the SU's presence in place of a position reported by the SU. The AP measures its distance to the device with the ranging procedure of its radio standard and signs a commitment that only the requester can open, using the NIST-standardized ML-DSA~\cite{dang2024module}. The DB answers for the AP's attested area, so no SU coordinates are ever sent, and the proof is renewed with each heartbeat, so a grant does not outlive the SU's presence.


$\bullet$ {\em \textbf{PU Privacy Independent of the Number of Queries:}} We protect PU records at registration instead of at every answer. Each record is released once as an enlarged virtual protection disk whose center is shifted by a seeded planar Laplace draw~\cite{andres2013geo}, and every answer is computed from this release. We prove that the release is $(\varepsilon,\delta)$-geo-indistinguishable, that it never weakens interference protection, and that any number of queries, heartbeats, channels, and DBs reveals no more than the release itself. In simulation, the adversary's error in locating a PU stays at 0.27 to 0.29 km from 4 to 256 queries, while under fresh noise per answer it falls to 9 m.


\looseness-1 $\bullet$ {\em \textbf{Security Analysis, Implementation, and Evaluation:}} We formalize the four properties as security games and prove them by reduction to ML-DSA, the anonymous credential, learning with rounding with a binary secret, and the planar Laplace mechanism. We implement every step and measure it on a single core. A query costs about 560~ms and 90~KB, 59\% below PACDoSQ~\cite{darzi2024privacy} and 42\% below QLAP~\cite{darzi2026qlap}, and its location proof costs 0.2~ms, against 82.7~ms in QPADL~\cite{darzi2026qpadl} and 489~ms in QLAP. A heartbeat costs the DB 0.03~ms. We compare $\sparq$ with fifteen privacy-preserving DB-CRN schemes and evaluate its PU privacy, SU utility, and scalability in ns-3.


\textbf{Improvements over the QLAP framework.} A preliminary version of this work, QLAP~\cite{darzi2026qlap}, appeared at MobiArch 2026. $\sparq$ extends it in five ways. \textit{(i) Location proof:} QLAP signed the proof with a lattice ring signature over all APs and verified it with a second credential showing. $\sparq$ uses one ML-DSA signature on a commitment, which lowers the proof cost from $489$~ms to $0.2$~ms and allows renewal at every heartbeat. \textit{(ii) Query rate:} QLAP left the queries per credential unbounded. $\sparq$ caps them at $k$ per epoch with a tag proven inside the credential showing, so a query needs one showing instead of two. \textit{(iii) PU privacy:} QLAP did not protect the PU records. $\sparq$ releases each record once and proves a geo-indistinguishability bound independent of the number of queries. \textit{(iv) Grant lifecycle:} $\sparq$ follows the CBRS heartbeat and relinquish model with a hash chain, so a grant ends when the SU leaves or stops renewing. \textit{(v) Analysis and evaluation:} the threat model, the game-based proofs, the full implementation, the comparison with fifteen schemes, and the ns-3 evaluation are new. Overall, the query cost falls from $957.3$~ms to about $560$~ms.

\section{Preliminaries and Building Blocks} \label{sec:preliminaries}
This section gives the notation, the DB-CRN setting, and the building blocks of $\sparq$.

\noindent \textbf{Notation:} $\lambda$ is the security parameter, $\{0,1\}^{*}$ the set of all bit strings, and $x\|y$ the concatenation of $x$ and $y$. $x\asrandom S$ draws $x$ uniformly from the set $S$, and $x\as f(\cdot)$ assigns the output of $f$ to $x$. $H:\{0,1\}^*\to\{0,1\}^{\lambda}$ is a cryptographic hash function, $H^{i}(x)$ denotes $i$ repeated applications of $H$ to $x$, and $F_K$ is a pseudorandom function (PRF) with key $K$. For integers $p\mid q$, $\mathbb{Z}_q$ denotes the integers modulo $q$, and $\lfloor y\rfloor_p=\lfloor y\cdot p/q\rfloor\in\mathbb{Z}_p$ rounds $y\in\mathbb{Z}_q$ to its $\log_2 p$ most significant bits, applied coordinate-wise to vectors. Vectors and matrices are written in bold. For a point $c\in\mathbb{R}^2$, $|c|$ is its Euclidean norm. $t_{\mathrm{now}}$ is the current time and $\perp$ denotes rejection. Table~\ref{tab:notation} lists the symbols and parameters used throughout $\sparq$. 

\begin{table}[t]
\scriptsize
\centering
\caption{Symbols and parameters of $\sparq$}\label{tab:notation}
\setlength{\tabcolsep}{3pt}
\begin{tabular}{@{}l p{3.9cm} l@{}}
\toprule
\textbf{Symbol} & \textbf{Meaning} & \textbf{Default} \\
\midrule
\multicolumn{3}{@{}l}{\underline{\textit{Time}}}\\
$\tw$ & epoch (validity of one spectrum grant) & $1$~h \\
$T_{\hb}$ & heartbeat period & $60$~s \\
$n_{\hb}$ & hash-chain length, $(\tw+W)/T_{\hb}$ & $70$ \\
$T_{\mathrm{stop}}$ & grace period to stop transmitting & $60$~s \\
$T_{\pol}$ & lifetime of a proof of location & $30$~s \\
$W$ & window before the next epoch in which a query for it is accepted & $10$~min \\
\multicolumn{3}{@{}l}{\underline{\textit{Keys and credentials}}}\\
$pp,(\pk_\ci,\sk_\ci)$ & PQ-AC parameters and CI issuer keys & \\
$(\pk'_\ci,\sk'_\ci)$ & CI ML-DSA keys for AP certificates & \\
$(\pk_\ap,\sk_\ap), cert_\ap$ & AP ML-DSA keys and certificate & \\
$(\pk_\su,\sk_\su), \cred_\su$ & SU keys and credential & \\
$A,\ A_D$ & attributes $(class,exp)$; disclosed subset $(class)$ & \\
$K$ & PRF key shared by the PSDs & \\
\multicolumn{3}{@{}l}{\underline{\textit{Epoch tags}}}\\
$k$ & queries per credential per epoch, set per device class & $8$ \\
$s$ & SU tag secret, $s\in\{0,1\}^N$ & $N=1024$ \\
$(q,p,m_t)$ & tag modulus, rounding modulus, tag length & $(2^{13},2^{10},32)$ \\
\multicolumn{3}{@{}l}{\underline{\textit{Location and grants}}}\\
$loc_\ap,\Delta_\ap$ & AP position and certified attestation radius & $\Delta_\ap=100$~m \\
$e_\ap$ & ranging accuracy of the AP's radio & $10$~m \\
$cm, r$ & commitment and its opening & \\
$gid, \mathcal{C}$ & grant identifier and requested channels & \\
\multicolumn{3}{@{}l}{\underline{\textit{PU privacy}}}\\
$\varepsilon, R$ & privacy level and shift bound & $6$/km, $1.5$~km \\
\bottomrule
\end{tabular}
\end{table}
\setlength{\textfloatsep}{0pt}

\subsection{System Architecture: DB-CRN} \label{subsec:systemarch}
\begin{figure}[t]
    \centering
    \includegraphics[width=\linewidth]{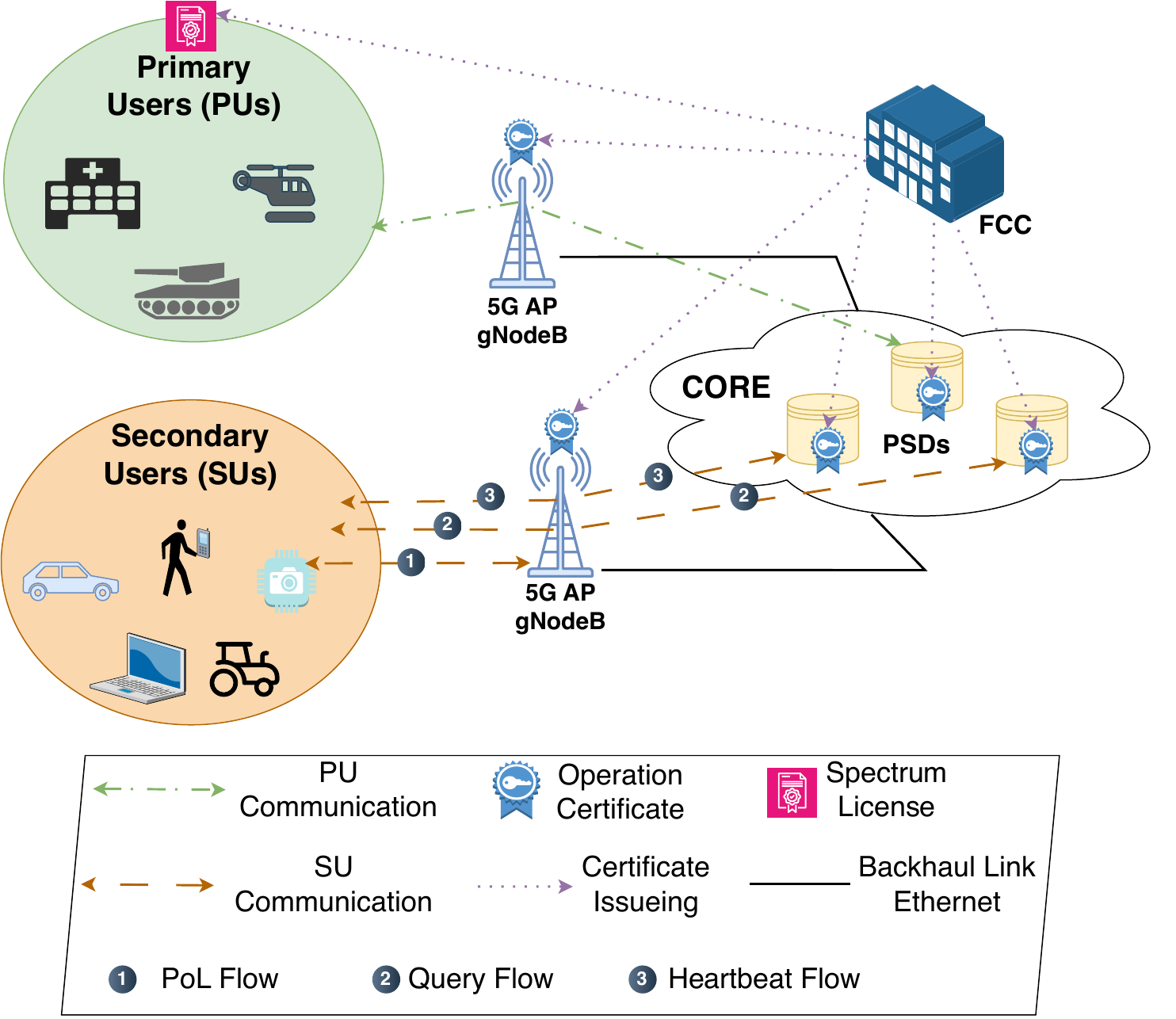}
    \caption{DB-CRN system model of $\sparq$.}
    \label{fig:db-crn-system-architecture}
\end{figure}

We consider the DB-CRN architecture used in the TVWS and CBRS bands~\cite{PATIL2024110697,caleffi2014database,agarwal2022survey}. A regulator sets the rules and accredits the spectrum databases; the databases hold the incumbent records and decide each device request, and unlicensed devices reach the databases over the Internet through the access network. Fig.~\ref{fig:db-crn-system-architecture} shows the five entities of this architecture, described below.



\begin{itemize}[leftmargin=*]
\item \textbf{\textit{Regulator and Credential Issuer (CI):}} The regulator (e.g., the FCC~\cite{fcc_part15H,fcc_part96}) sets the protection requirements for incumbents and the technical rules for unlicensed devices, and accredits the operators of spectrum databases. A regulator-accredited public-key infrastructure, which we call the CI, issues device credentials and AP certificates.

\item \textbf{\textit{Private Spectrum Databases (PSDs):}} PSDs are certified database operators, such as CBRS SAS administrators or TVWS DB providers. They hold the incumbent records and answer each device request with the permitted channels, the maximum transmit power, and the validity period~\cite{chen2015protocol,grissa2021anonymous}. Several PSDs operate in parallel with synchronized DBs.

\item \textbf{\textit{Primary Users (PUs):}} PUs are the protected incumbents of a band, such as TV broadcasters in TVWS, or federal radars, fixed satellite earth stations, and priority licensees in CBRS. Their location, protection contour, and activity are registered with the PSDs, which enforce their protection. PUs do not take part in the query process.

\item \textbf{\textit{Secondary Users (SUs):}} SUs are unlicensed portable or mobile devices that may transmit only on channels approved by a PSD. They behave like Mode~II personal/portable white-space devices, which query the DB over the Internet and must query again after moving more than $100$~m~\cite{fcc_part15H}.

\item \textbf{\textit{Access Points (APs):}} APs are certified wireless infrastructure nodes, such as Wi-Fi routers or 5G gNodeBs, through which SUs reach the PSDs. An AP can measure its distance to the devices it serves, which $\sparq$ uses to attest their location. APs make no spectrum decisions.
\end{itemize}

\looseness-1 \noindent\textbf{Communication Flow:} An SU associates with a nearby AP over its radio interface (e.g., IEEE~802.11 or 5G~NR) and reaches the PSD over the AP's IP backhaul. The two exchange application-layer messages defined by PAWS~\cite{chen2015protocol} for TVWS and by the WInnForum SAS-CBSD interface~\cite{winnforum_sascbsd} for CBRS. The exchange runs on two timescales. In the spectrum query, the SU reports its location and device parameters and receives the permitted channels, power limits, and validity period. Under TVWS rules, a new query is required at power-up, after a move of more than $100$~m, and at least once per hour~\cite{fcc_part15H}. During transmission, a CBRS device renews its grant with heartbeats about one minute apart and must stop within $60$~s once the grant expires, which lets the database withdraw a grant within $300$~s of detecting incumbent activity~\cite{fcc_part96,winnforum_sascbsd}. $\sparq$ keeps this message sequence and these timers and changes what two messages carry: the query reports an attested AP region in place of the device's coordinates, and the SU authenticates with its credential rather than a TLS client certificate.

\subsection{Building Blocks} \label{subsec:buldingblocks}
\noindent \textbf{Anonymous Credentials (AC):} An anonymous credential lets a user obtain an issuer's signature on a set of attributes and later prove that it holds such a signature, disclosing only the attributes it chooses. The verifier cannot link two proofs to each other or to the issuance. The main algorithms are summarized below (see~\cite{argo2024practical}).

\begin{definition}[Post-Quantum Anonymous Credential] \label{def:AC} \normalfont
A PQ-AC scheme consists of the following algorithms and protocols:
\begin{itemize}[leftmargin=*]

    \item ${pp \leftarrow \setup(1^\lambda)}$: Given the security parameter $\lambda$, outputs the public parameters $pp$, which all other algorithms take as an implicit input.

    \item ${(\pk_I, \sk_I) \leftarrow \okeygen(pp)}$: Outputs the issuer key pair.

    \item ${(\pk_U, \sk_U) \leftarrow \ukeygen(pp)}$: Outputs a user key pair.

    \item \looseness-1 ${\cred_U \leftarrow \issue(\pk_I, \sk_I, \pk_U, \sk_U, A, A_H)}$: An interactive protocol between the issuer and the user. The attributes $A$ are known to both. The hidden attributes $A_H$ are chosen by the user, committed, and proven well-formed, so the issuer never learns them. The user obtains a credential $\cred_U$ on $(\pk_U, A, A_H)$, and the issuer learns only whether the protocol succeeded.


    \item ${\credprove(\pk_I, \sk_U, \cred_U, A_D, \mathcal{R}, m) \rightarrow \pi}$ and ${\credverify(\pk_I, A_D, \mathcal{R}, m, \pi) \rightarrow \{0,1\}}$: The non-interactive showing. The user proves in zero knowledge that it holds a valid credential whose attributes include the disclosed subset $A_D \subseteq A$, and that the remaining attributes, including $A_H$, satisfy a relation $\mathcal{R}$. The proof $\pi$ is bound to a message $m$ and is valid only in the context $m$ represents.

\end{itemize}
\end{definition}

The scheme is unforgeable, as no proof verifies unless a credential was issued on the disclosed attributes and on hidden attributes satisfying $\mathcal{R}$. It is anonymous, as a proof reveals nothing beyond $A_D$, $\mathcal{R}$, and $m$. Both properties rest on the Module-LWE and Module-SIS problems~\cite{argo2024practical}. The relation $\mathcal{R}$ is proven with the zero-knowledge proof system of~\cite{lyubashevsky2022lattice}, which supports linear and quadratic equations over the hidden attributes together with binary and range constraints. $\sparq$ uses this to prove a statement about a hidden attribute inside the showing (Section~\ref{subsec:initialsetup}).


\noindent \textbf{Digital Signatures:} We use ML-DSA, the module-lattice signature standardized in FIPS~204~\cite{dang2024module}, with $(\pk,\sk) \leftarrow \mldsa.\keygen(1^\lambda)$, $\sigma \leftarrow \mldsa.\sign(\sk, m)$, and $\{0,1\} \leftarrow \mldsa.\verify(\pk, m, \sigma)$. ML-DSA is existentially unforgeable under chosen-message attacks.


\noindent \textbf{Learning With Rounding (LWR):} The LWR assumption of Banerjee et al.~\cite{banerjee2012pseudorandom} states that the rounded product $\lfloor \mathbf{D}s \rfloor_p$ of a public matrix $\mathbf{D}$ and a secret vector $s$ is pseudorandom. The low-order bits dropped by the rounding act as the error term of a learning-with-errors sample, so no noise is sampled. $\sparq$ uses a binary secret.


\begin{definition}[LWR with binary secret] \label{def:LWR} \normalfont
Let $N$, $m_t$, and $Q$ be positive integers and $s \asrandom \{0,1\}^N$. The decision LWR problem is to distinguish $\{(\mathbf{D}_i, \lfloor \mathbf{D}_i s \rfloor_p)\}_{i=1}^{Q}$ from $\{(\mathbf{D}_i, \mathbf{u}_i)\}_{i=1}^{Q}$, where each $\mathbf{D}_i \asrandom \mathbb{Z}_q^{m_t \times N}$ and each $\mathbf{u}_i \asrandom \mathbb{Z}_p^{m_t}$.
\end{definition}


Under this assumption, rounded products of one secret under different public matrices are indistinguishable from independent random vectors, which makes the epoch tags of $\sparq$ unlinkable across epochs and indices. An adversary obtains at most $Q = k$ samples per epoch of the credential lifetime. Section~\ref{sec:performance} estimates the hardness of this problem for our parameters.


\noindent \textbf{Geo-indistinguishability:} Differential privacy bounds how much the output distribution of a randomized mechanism can change when one record of its input changes~\cite{dwork2025differential}. Geo-indistinguishability~\cite{andres2013geo} adapts this to locations by letting the bound grow with the distance between two inputs: nearby locations must produce nearly the same output distribution, while distant ones may be distinguished. We use its approximate variant, with an additive $\delta$ as in $(\varepsilon,\delta)$-differential privacy.


\begin{definition}[$(\varepsilon,\delta)$-geo-indistinguishability] \label{def:geo} \normalfont
A randomized mechanism $M:\mathbb{R}^2 \rightarrow \mathbb{R}^2$ is $(\varepsilon,\delta)$-geo-indistinguishable for pairs at distance at most $d$ if, for all $c_1, c_2 \in \mathbb{R}^2$ with $|c_1 - c_2| \le d$ and all measurable sets $S \subseteq \mathbb{R}^2$, $\Pr[M(c_1) \in S] \le e^{\varepsilon |c_1 - c_2|} \Pr[M(c_2) \in S] + \delta$.
\end{definition}


The guarantee is preserved under post-processing: any function of $M(c)$, including every answer the PSD derives from a released PU record, satisfies the same bound~\cite{dwork2025differential}.

\section{Threat and Security Model} \label{sec:threatmodel}
This section defines the adversary, the attacks it can mount, and the properties $\sparq$ provides.


\vspace{-3mm}
\subsection{Threat Model and Scope} \label{subsec:threatmodel}
\noindent \textbf{Adversary:} We consider a quantum probabilistic polynomial-time (QPT) adversary that controls the wireless channel between SUs and APs and the Internet path between APs and PSDs: it can read, inject, modify, replay, delay, and drop messages. It can register and operate polynomially many SUs with valid credentials, run them in coordination, share their secrets, and deviate from the protocol in any way.

\noindent \textbf{Trust Assumptions:}
\begin{itemize}[leftmargin=*]
\item \textit{CI:} trusted. It issues credentials and AP certificates correctly, keeps its signing keys secret, and serves one device at a time in an offline, rate-limited registration.

\item \textit{PSDs:} honest-but-curious toward SUs and trusted with PU records. A PSD follows the protocol, including Algorithm~\ref{Alg:PUprivacy}, but may use everything it receives to identify, locate, or track SUs. PSDs do not disclose PU records, and only they hold the PRF key $K$, which the CI generates at setup.

\item \textit{APs:} honest for attestation and curious otherwise. An AP keeps its signing key secret, signs a PoL only for a device it has measured within $\Delta_\ap-e_\ap$, at most twice per device per $T_{\hb}$, and relays SU records unopened. It knows the link-layer identity of the devices it serves, may try to learn their spectrum activity, and retains no record of issued PoLs beyond $T_{\pol}$. APs and PSDs do not collude.

\item \looseness-1 \textit{SUs:} malicious. An SU may lie about its position, replay or forward messages, reuse or share credentials, query more often than allowed, and flood the PSD. Its application software is under the adversary's control, but its radio firmware is certified and unmodified, as 47 CFR 96.39(g) requires of CBRS devices~\cite{fcc_part96}, so the ranging exchange with the AP returns the true distance within the ranging accuracy $e_\ap$.

\item \textit{PUs:} passive. They register their records with the PSDs and take no part in the protocol.
\end{itemize}

\noindent \textbf{Channel and Leakage:} SU-to-PSD traffic runs over TLS 1.3 with a hybrid ML-KEM key exchange and an ML-DSA server certificate, so the transport is post-quantum. Only the PSD is authenticated by TLS. The SU authenticates with its credential instead of a client certificate, a deliberate departure from the SAS-CBSD security profile~\cite{winnforum_sascbsd}. The SU hands each query and heartbeat to its AP as an envelope $(cm,\langle x\rangle)$, where $\langle x\rangle$ is the TLS record carrying $x$ to the PSD. The AP reads only $cm$ and forwards $\langle x\rangle$ over a mutually authenticated backhaul on which it presents $cert_\ap$, so the PSD sees the AP rather than the SU and knows which AP relayed each record. TLS hides the content from the AP and from outside observers but not from the PSD. For each query, the PSD therefore learns the AP identity with its certified position and radius, the epoch, the tag, the disclosed attribute $class$, the requested channels, the heartbeat chain head, and the arrival time; for each heartbeat, it learns the grant identifier, the chain value, and a fresh PoL from the same AP. It does not learn the SU's identity, credential, position within the AP's disk, tag secret, or tag index, nor its expiry date beyond the fact that it has not passed. The anonymity set of an SU is thus the set of SUs of the same class that query through the same AP in the same epoch; on a small cell this set can be small, and $\sparq$ provides unlinkability within it rather than hiding the AP. The released PU record reveals the protection radius at the granularity of the classes $\kappa_1,\dots,\kappa_L$ by design; the privacy claim is for the center.

\noindent \textbf{Out of Scope:} We exclude attacks that defeat ranging with modified radio hardware or a live relay between two devices, denial of service against the AP's radio interface, compromise of the CI, an AP's signing key, or a PSD, traffic analysis across AP and PSD logs, which would require the two to collude, and side channels on the devices. An SU that transmits without a grant, on another channel, or above the granted power is not stopped by any database protocol; as in all DB-CRNs, this is a matter of spectrum sensing and enforcement. For PUs, $\sparq$ protects the location of a record against inference from query answers; inference of when a PU is active from changes in the granted powers, and the protection of records held by a compromised PSD, are not addressed.

\vspace{-2mm}
\subsection{Attack Scenarios} \label{subsec:attacks}
Under this model, we consider the following attacks:
\begin{itemize}[leftmargin=*]
\item \textit{A1, Location spoofing:} An SU outside an AP's coverage, or one that has left it, tries to obtain or keep a grant for that AP's area, for example by replaying an old PoL, presenting a PoL issued to another SU, running an emulated device, or sending heartbeats after leaving.

\item \textit{A2, Budget abuse and flooding:} An SU, or a group sharing credentials, tries to obtain more than $k$ grants per credential per epoch by reusing tags, sending one query to several PSDs, or replaying accepted queries, or floods the PSD to exhaust its proof-verification capacity.

\item \textit{A3, SU tracking by the PSD:} The PSD, possibly helped by other SUs, tries to link queries, grants, or heartbeats of one SU across epochs, APs, or indices, or to learn its identity or its position inside the AP's disk.

\item \textit{A4, PU location inference:} An adversary controlling many SUs at chosen positions uses the returned powers to estimate the true center or radius of a PU record, within one epoch or across many.
\end{itemize}

\vspace{-2mm}
\subsection{Security Goals} \label{subsec:securitygoals}
$\sparq$ provides the following properties against the adversary above, stated and proven in Section~\ref{sec:security}.

\begin{itemize}[leftmargin=*]
\item \looseness-1 \textit{Location assurance:} a query or heartbeat is accepted only if the AP named in it measured the sending device within $\Delta_\ap$ within the last $T_{\pol}$ and relayed the message for that device, and the granted power is safe for every position in that disk.

\item \textit{Bounded queries:} each credential yields at most $k$ accepted queries per epoch across all PSDs, and an SU without a valid credential yields none.

\item \textit{SU anonymity and unlinkability:} beyond the leakage listed above, the PSD learns nothing about which credential produced a query and cannot link two queries of one SU in different epochs or under different indices.

\item \textit{PU location privacy:} the released PU record is $(\varepsilon,\delta)$-geo-indistinguishable from the true one, independently of the number of queries answered from it.

\item \textit{Post-quantum security:} every component rests on lattice problems or hash functions, with no assumption known to be broken by a quantum computer.
\end{itemize}

\section{The Proposed Scheme: $\sparq$} \label{sec:proposedscheme}
This section presents $\sparq$. We first set up each entity and define the two objects that $\sparq$ adds to a spectrum query, the epoch tag and the proof of location, and then give the protocol in Algorithms~\ref{Alg:sparq} and~\ref{Alg:PUprivacy}.

\subsection{$\sparq$ Initial Setup}
\label{subsec:initialsetup}

\noindent\textbf{System Initialization:} The CI runs $pp\as\setup(1^\lambda)$ and $(\pk_\ci,\sk_\ci)\as\okeygen(pp)$ for credentials, generates an ML-DSA key pair $(\pk'_\ci,\sk'_\ci)$ for AP certificates, and gives the PSDs a PRF key $K$; $pp$, $\pk_\ci$, and $\pk'_\ci$ are public. An SU registers once: it generates $(\pk_\su,\sk_\su)\as\ukeygen(pp)$, draws a tag secret $s\asrandom\{0,1\}^N$, and runs $\cred_\su\as\issue(\pk_\ci,\sk_\ci,\pk_\su,\sk_\su,A,\{s\})$ with the CI. The CI sets the attributes $A=(class,exp)$, the device class and the expiry period, while $s$ stays hidden from it. At query time the SU discloses only $A_D=(class)$ and proves $exp\ge\tw$ inside the showing.

\noindent\textbf{Database Architecture:} The PSDs keep one synchronized database $\db$ of PU records. Record $j$ holds the site identifier $site_j$, the channel $\ch_j$, an activity flag $a_j$, and a virtual protection disk $V_j=(c'_j,r_{v,j})$. The true center $c_j$ and radius $r^0_j$ are used only at registration and never stored: the radius is rounded up to the nearest class $\bar r_j\in\{\kappa_1,\dots,\kappa_L\}$ and enlarged by $R$, and the center is shifted by a planar Laplace vector truncated to length $R$ and seeded by $F_K(site_j\|\bar r_j)$ (Algorithm~\ref{Alg:PUprivacy}), so all records of a site carry the same shift at every PSD. Updates to the channel or the activity flag keep the release, a new radius class yields an independent one, and a site whose center changes is registered under a new identifier. Queries are answered from $V_j$ alone: the permitted power is at most $P_{\max}(class)$, the maximum power of the device class, and is capped by $h(d_j)$, an increasing function set by the regulator of the clearance $d_j$ from a protected disk.

\noindent\textbf{Access Point Configuration:} Each AP holds an ML-DSA key pair $(\pk_\ap,\sk_\ap)$ and a certificate $cert_\ap\as\mldsa.\sign(\sk'_\ci,\id_\ap\|\pk_\ap\|loc_\ap\|\Delta_\ap\|val_\ap)$, where $loc_\ap$ is its position, $\Delta_\ap$ the largest distance at which it may attest a device, and $val_\ap$ the validity period; the CI publishes revoked certificates to the PSDs. The AP measures its distance to a device with the ranging procedure of its radio (fine time measurement in IEEE~802.11az or 5G~NR positioning), written $d\as\range(n)$ for a fresh nonce $n$. Since the SU's radio firmware is certified (Section~\ref{subsec:threatmodel}), $d$ is accurate to within $e_\ap$, and the AP attests only devices with $d\le\Delta_\ap-e_\ap$, so every attested device lies inside $\Delta_\ap$. The AP issues at most two PoLs per device per $T_{\hb}$, keyed by the device's link-layer identity, which covers one heartbeat and one renewal per minute and bounds the proof verifications a device can force at the PSD. It keeps each attested commitment for $T_{\pol}$ and relays a query or heartbeat once, and only if its commitment was attested for the sending device, and the PSD accepts a message only from the AP named in its PoL, which binds each attestation to the session that uses it.

\noindent\textbf{Epoch Tags:} $\sparq$ limits each credential to $k$ queries per epoch without identifying it. The CI sets $k$ per device class, giving mobile classes a larger $k$, since every change of AP or move beyond the regulator's distance consumes an index. For epoch $\tw$ and index $j\in\{1,\dots,k\}$, the SU derives \vspace{-1mm}
\begin{equation}\label{eq:tag}
\hspace{-3mm}\tagg(s,\tw,j)=\big\lfloor \mathbf{D}_{\tw,j}\,s \bmod q\big\rfloor_p, \mathbf{D}_{\tw,j}=H_{\mathbf{D}}(\tw\|j), \vspace{-1mm}
\end{equation}
where $H_{\mathbf{D}}$ expands its input into a uniform matrix in $\mathbb{Z}_q^{m_t\times N}$. The same $(s,\tw,j)$ always yields the same tag, so a PSD detects a reused index, while tags under different $(\tw,j)$ are unlinkable under LWR (Definition~\ref{def:LWR}). The SU proves that its tag satisfies~\eqref{eq:tag} for an undisclosed index selected by a one-hot vector $b\in\{0,1\}^k$: \vspace{-1mm}
\begin{align}\label{eq:rtag}
\mathcal{R}_{tag}:\ &\textstyle\sum_{j=1}^{k} b_j\,\mathbf{D}_{\tw,j}\,s=\tfrac{q}{p}\,tag+\mathbf{e}+q\,\mathbf{c}\ \text{ over }\mathbb{Z},\\
&\textstyle\sum_j b_j=1,\ \mathbf{e}\in\{0,\dots,\tfrac{q}{p}-1\}^{m_t},\ \mathbf{c}\in\{0,\dots,N\}^{m_t},\nonumber
\end{align}
where $\mathbf{e}$ holds the dropped low-order bits and $\mathbf{c}$ the wrap-around modulo $q$. Since $q$ and $p$ are powers of two, each product has exactly one rounding, so one index cannot yield two tags. The proof system works modulo a prime $\hat q\gg qN$, so~\eqref{eq:rtag} holds over the integers as written; $b$, $\mathbf{e}$, and $\mathbf{c}$ enter the witness in binary form, and $exp\ge\tw$ is a range constraint. This adds fewer than $500$ binary coefficients to a witness of about $13{,}500$. The SU thus proves $\mathcal{R}_{\sparq}$: $\cred_\su$ is valid on $(\pk_\su,A,s)$ with disclosed $A_D$, $exp\ge\tw$, and $\mathcal{R}_{tag}$ holds, so the PSD learns the device class but neither the expiry date nor the index. Each tag has one home PSD, $\owner(tag)=H(tag)\bmod n_{\psd}$ among the $n_{\psd}$ PSDs, which alone accepts it, so the per-epoch tag tables $\mathcal{T}[\tw]$ need no synchronization. An epoch is accepted, $\accept(\tw)=1$, if it is the current one, or the next one with less than $W$ left in the current one, so an SU can renew before the boundary.

\noindent\textbf{Proof of Location (PoL):} A PoL is an ML-DSA signature by an AP stating that, at time $t$, the holder of a commitment $cm$ was within $\Delta_\ap$ of it:
\begin{itemize}[leftmargin=*]
\item $\pol\as\pol.\gen(\sk_\ap,cert_\ap,\tw,n,cm)$: sets $t\as t_{\mathrm{now}}$ and $\mu\as\texttt{"PoL"}\|\id_\ap\|\tw\|t\|n\|cm$, and returns $\pol\as(\id_\ap,cert_\ap,\tw,t,n,\sigma)$ with $\sigma\as\mldsa.\sign(\sk_\ap,\mu)$.
\item $\{0,1\}\as\pol.\verify(\pk'_\ci,\pol,cm,\tw)$: returns $1$ if $cert_\ap$ is valid, unexpired, and unrevoked under $\pk'_\ci$, the epoch in $\pol$ equals $\tw$ with $\accept(\tw)=1$, $t_{\mathrm{now}}-t\le T_{\pol}$, and $\mldsa.\verify(\pk_\ap,\mu,\sigma)=1$.
\end{itemize}
The commitment $cm=H(tag\|r)$ binds the PoL to a value that only its requester can open, and $(t,n)$ make it fresh and specific to one request. The AP sees only $cm$, never the tag or the credential.


\subsection{$\sparq$ Main Operations}
\label{subsec:mainoperations}
\begin{figure}[t]
    \centering
\includegraphics[width=0.55\textwidth,height=10cm,keepaspectratio]{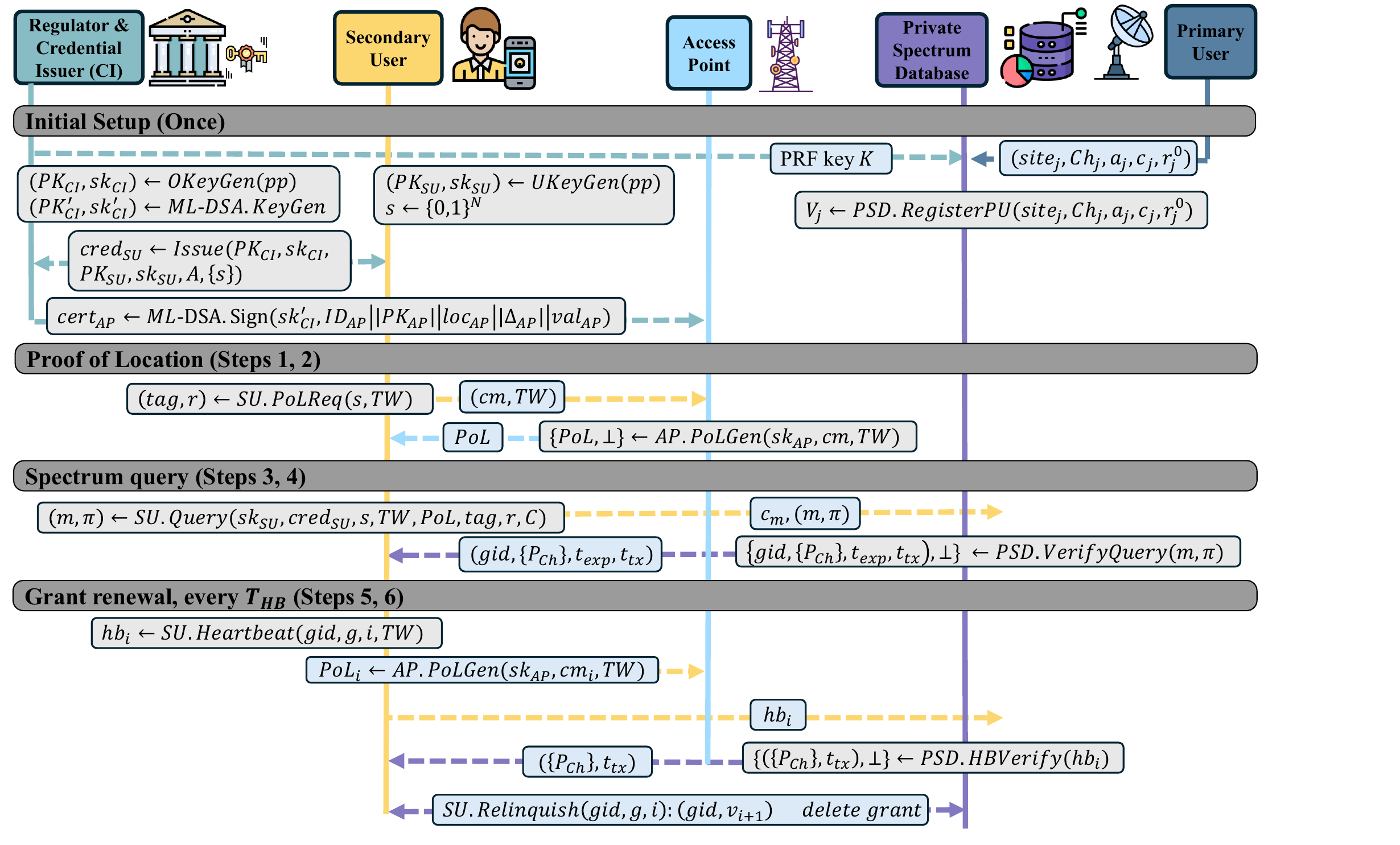}
    \vspace{-4mm}
    \caption{Overview of the $\sparq$ main operations.}
    \label{fig:sparqoperations}
\end{figure}

Algorithm~\ref{Alg:sparq} specifies the operations of the SU, the AP, and the PSD, and Algorithm~\ref{Alg:PUprivacy} the PU side at the PSD; Fig.~\ref{fig:sparqoperations} summarizes the flow. An SU obtains a PoL from its AP, sends one query to the home PSD of its tag, and keeps the resulting grant alive with heartbeats until it expires or is relinquished.

 
\begin{algorithm}[t]
\footnotesize
\caption{$\sparq$ Scheme}\label{Alg:sparq}
\begin{algorithmic}
    \Statex \squarenum{1} \underline{$(tag,r) \as \su.\polreq(s,\tw)$}:\vspace{+1mm}
    \State $1$:~~$j \as$ an unused index in $\{1,\dots,k\}$ for $\tw$; mark $j$ as used
    \State $2$:~~$tag \as \tagg(s,\tw,j)$
    \State $3$:~~$r \asrandom \{0,1\}^{\lambda}$, $cm \as H(tag\|r)$
    \State $4$:~~Send $(cm,\tw)$ to $\ap$
    
    \algrule
    
    \Statex \squarenum{2} \underline{$\{\pol,\perp\} \as \ap.\polgen(\sk_\ap,cm,\tw)$}:\vspace{+1mm}
    \State $5$:~~\textbf{If}~$0 = \accept(\tw)$ \textbf{or} two PoLs were issued to this device within \\ 
    \hspace{+6mm} $T_{\hb}$, \textbf{Return}~$\perp$
    \State $6$:~~$n \asrandom \{0,1\}^{\lambda}$, $d \as \range(n)$
    \State $7$:~~\textbf{If}~$d > \Delta_\ap - e_\ap$, \textbf{Return}~$\perp$
    \State $8$:~~Keep $cm$ for this device for $T_{\pol}$;\\ \hspace{+4mm} \textbf{Return}~$\pol \as \pol.\gen(\sk_\ap,cert_\ap,\tw,n,cm)$
    \algrule
    \Statex \squarenum{3} \underline{$(m,\pi) \as \su.\query(\sk_\su,\cred_\su,s,\tw,\pol,tag,r,\mathcal{C})$}:\vspace{+1mm}
    \State $9$:~~$\id_\psd \as \owner(tag)$
    \State $10$:~$g \asrandom \{0,1\}^{\lambda}$, $v_0 \as H^{n_{\hb}}(g)$
    \State $11$:~$m \as (\id_\psd,\tw,\pol,tag,r,A_D,\mathcal{C},v_0)$
    \State $12$:~$\pi \as \credprove(\pk_\ci,\sk_\su,\cred_\su,A_D,\mathcal{R}_{\sparq},m)$
    \State $13$:~Send $(cm,\langle m,\pi\rangle)$ to $\ap$, which forwards $\langle m,\pi\rangle$ to $\id_\psd$ once, and 
    \Statex ~~~~~only if it attested $cm$ for this device within $T_{\pol}$
    
    \algrule
    
    \Statex \squarenum{4} \underline{$\{(gid,\{P_\ch\},t_{\mathrm{exp}},t_{\mathrm{tx}}),\perp\} \as \psd.\verifyquery(m,\pi)$}:\vspace{+1mm}
    \State $14$:~\textbf{If}~$\id_\psd$ is not this $\psd$ \textbf{or} $\id_\psd \neq \owner(tag)$ \textbf{or} the sender is
    \Statex ~~~~~not the $\id_\ap$ in $\pol$, \textbf{Return}~$\perp$
    \State $15$:~\textbf{If}~$0 = \pol.\verify(\pk'_\ci,\pol,H(tag\|r),\tw)$, \textbf{Return}~$\perp$
    \State $16$:~\textbf{If}~$tag \in \mathcal{T}[\tw]$, \textbf{Return}~$\perp$
    \State $17$:~\textbf{If}~$0 = \credverify(\pk_\ci,A_D,\mathcal{R}_{\sparq},m,\pi)$, \textbf{Return}~$\perp$
    \State $18$:~$\mathcal{T}[\tw] \as \mathcal{T}[\tw] \cup \{tag\}$
    \State $19$:~Read $(\id_\ap,loc_\ap,\Delta_\ap)$ from $cert_\ap$ in $\pol$ and $class$ from $A_D$
    \State $20$:~\textbf{For each}~$\ch \in \mathcal{C}$: $P_\ch \as \psd.\respond(loc_\ap,\Delta_\ap,\ch,class)$
    \State $21$:~$gid \asrandom \{0,1\}^{\lambda}$, $t_{\mathrm{exp}} \as$ end of $\tw$, $t_{\mathrm{tx}} \as \min\{t_{\mathrm{now}}+T_{\hb}+$\\ ~~~~~$T_{\mathrm{stop}},\,t_{\mathrm{exp}}\}$
    \State $22$:~Store $\grant \as (gid,\tw,\id_\ap,loc_\ap,\Delta_\ap,class,\mathcal{C},t_{\mathrm{exp}})$
    \Statex ~~~~~with $(v_{\mathrm{last}},i_{\mathrm{last}}) \as (v_0,0)$
    \State $23$:~\textbf{Return}~$(gid,\{P_\ch\},t_{\mathrm{exp}},t_{\mathrm{tx}})$
    
    \algrule
    
    \Statex \squarenum{5} \underline{$hb_i \as \su.\heartbeat(gid,g,i,\tw)$}:\vspace{+1mm}
    \State $24$:~$v_i \as H^{n_{\hb}-i}(g)$, $r_i \asrandom \{0,1\}^{\lambda}$, $cm_i \as H(gid\|v_i\|r_i)$
    \State $25$:~$\pol_i \as \ap.\polgen(\sk_\ap,cm_i,\tw)$ from the same $\ap$ as in Step~\squarenum{2}
    \State $26$:~$hb_i \as (gid,i,v_i,r_i,\pol_i)$; send $(cm_i,\langle hb_i\rangle)$ to $\ap$, which forwards 
    \Statex ~~~~$\langle hb_i\rangle$ to $\id_\psd$ once, only if it attested $cm_i$ for this device within $T_{\pol}$
    
    \algrule
    
    \Statex \squarenum{6} \underline{$\{(\{P_\ch\},t_{\mathrm{tx}}),\perp\} \as \psd.\hbverify(hb_i)$}:\vspace{+1mm}
    \State $27$:~Load $\grant$ by $gid$; \textbf{If}~none, $t_{\mathrm{now}} > t_{\mathrm{exp}}$, $i \le i_{\mathrm{last}}$, or $i > n_{\hb}$,\\ ~~~~~\textbf{Return}~$\perp$
    \State $28$:~\textbf{If}~$H^{\,i-i_{\mathrm{last}}}(v_i) \neq v_{\mathrm{last}}$, \textbf{Return}~$\perp$
    \State $29$:~\textbf{If}~$0 = \pol.\verify(\pk'_\ci,\pol_i,H(gid\|v_i\|r_i),\tw)$, \textbf{Return}~$\perp$
    \State $30$:~\textbf{If}~$\id_\ap$ in $\pol_i$ differs from $\id_\ap$ in $\grant$ \textbf{or} the sender is not
    \Statex ~~~~~that $\ap$, \textbf{Return}~$\perp$
    \State $31$:~\textbf{For each}~$\ch \in \mathcal{C}$: $P_\ch \as \psd.\respond(loc_\ap,\Delta_\ap,\ch,class)$
    \State $32$:~$(v_{\mathrm{last}},i_{\mathrm{last}}) \as (v_i,i)$
    \State $33$:~\textbf{Return}~$(\{P_\ch\},\ t_{\mathrm{tx}} \as \min\{t_{\mathrm{now}}+T_{\hb}+T_{\mathrm{stop}},\ t_{\mathrm{exp}}\})$
    
    \algrule
    
    \Statex \squarenum{7} \underline{$\su.\relinquish(gid,g,i)$}:\vspace{+1mm}
    \State $34$:~$\su$ sends $(gid,v_{i+1})$ to $\id_\psd$
    \State $35$:~$\psd$ deletes $\grant$ \textbf{If}~$H^{\,i+1-i_{\mathrm{last}}}(v_{i+1}) = v_{\mathrm{last}}$
\end{algorithmic}
\end{algorithm}
\setlength{\textfloatsep}{0pt}

\begin{algorithm}[t]
\footnotesize
\caption{PU Location Privacy at the $\psd$}\label{Alg:PUprivacy}
\begin{algorithmic}
    \Statex \squarenum{1} \underline{$\Delta \as \psd.\sampleshift(\varepsilon,R,seed)$}:\vspace{+1mm}
    \State $1$:~~Derive $u_1,u_2,\dots \in (0,1]$ from $H(seed\|1),H(seed\|2),\dots$
    \State $2$:~~\textbf{Repeat} with the next unused pair $(u_a,u_b)$:
    \State $3$:~~~~~~$\ell \as -(\ln u_a + \ln u_b)/\varepsilon$
    \State $4$:~~\textbf{Until}~$\ell \le R$
    \State $5$:~~$\theta \as 2\pi u_c$ with the next unused $u_c$
    \State $6$:~~\textbf{Return}~$\Delta \as (\ell\cos\theta,\ \ell\sin\theta)$
    
    \algrule
    
    \Statex \squarenum{2} \underline{$V_j \as \psd.\registerpu(site_j,\ch_j,a_j,c_j,r^0_j)$}:\vspace{+1mm}
    \State $7$:~~$\bar r_j \as \min\{\kappa_i : \kappa_i \ge r^0_j\}$, $r_{v,j} \as \bar r_j + R$
    \State $8$:~~$seed_j \as F_K(site_j\|\bar r_j)$
    \State $9$:~~$\Delta_j \as \psd.\sampleshift(\varepsilon,R,seed_j)$, $c'_j \as c_j + \Delta_j$
    \State $10$:~Store $(site_j,\ch_j,a_j,V_j)$ in $\db$, replacing any record with the same \\
    ~~~~$(site_j,\ch_j)$
    
    \algrule
    
    \Statex \squarenum{3} \underline{$P \as \psd.\respond(loc_\ap,\Delta_\ap,\ch,class)$}:\vspace{+1mm}
    \State $11$:~$P \as P_{\max}(class)$
    \State $12$:~\textbf{For each}~PU record $j$ with $\ch_j = \ch$ and $a_j = 1$:
    \State $13$:~~~~~$d_j \as |loc_\ap - c'_j| - r_{v,j} - \Delta_\ap$
    \State $14$:~~~~~\textbf{If}~$d_j \le 0$, \textbf{Return}~$P \as 0$
    \State $15$:~~~~~$P \as \min\{P,\ h(d_j)\}$
    \State $16$:~\textbf{Return}~$P$
\end{algorithmic}
\end{algorithm}
\setlength{\textfloatsep}{0pt}

\looseness-1 \textbf{PoL Request (Step~\squarenum{1}):} At the start of an epoch, after moving or changing AP, or after losing its grant, the SU takes an unused index $j$, computes $tag=\tagg(s,\tw,j)$ by~\eqref{eq:tag}, and sends the AP the epoch and a commitment $cm=H(tag\|r)$ with fresh randomness $r$, from which the AP learns nothing about the tag. The index is marked as used at once, since reusing it would repeat the tag and link the two attempts. An SU that has used all $k$ indices must wait for the next epoch, for which it may already request a PoL during the last $W$ of the current one.

\looseness-1 \textbf{PoL Generation (Step~\squarenum{2}):} The AP refuses if the epoch is not acceptable or the device has reached its PoL limit. Otherwise, it ranges the device with a fresh nonce $n$, refuses if $d>\Delta_\ap-e_\ap$, and keeps $cm$ for this device for $T_{\pol}$ to check the relayed query. It then returns a PoL, an ML-DSA signature that binds its certificate, the epoch, the current time, $n$, and $cm$. The nonce and the timestamp tie the PoL to this request, and the commitment makes it usable only by the SU that knows $r$.

\textbf{Query (Step~\squarenum{3}):} The SU locates the home PSD of its tag, $\owner(tag)$, and draws the seed $g$ of a hash chain whose head $v_0=H^{n_{\hb}}(g)$ anchors the heartbeats of the grant. The query $m$ holds the PSD identifier, the epoch, the PoL, the tag and its opening $r$, the disclosed attribute $class$, the requested channels $\mathcal{C}$, and $v_0$, and the proof $\pi$ shows $\mathcal{R}_{\sparq}$ bound to $m$. The only location information in $m$ is the AP certificate inside the PoL. The SU hands the TLS record carrying $(m,\pi)$ to the AP in an envelope with $cm$, and the AP forwards it unopened only if it attested $cm$ for this device.

\textbf{Query Verification (Step~\squarenum{4}):} The PSD runs its cheap checks before the credential proof and stops at the first failure. It confirms that it is the home PSD of the tag, so a query cannot be replayed at another PSD, and that the record arrived over the backhaul of the AP named in the PoL. It verifies the PoL against $H(tag\|r)$ and the epoch, and rejects a tag already in $\mathcal{T}[\tw]$, which catches a replayed query and a reused index. Only then does it verify $\pi$, which shows that the tag was formed correctly from the secret of a valid, unexpired credential. The check in line~16 and the insertion in line~18 are one atomic operation at the home PSD, so two concurrent queries with the same tag cannot both pass, and a query rejected at any check is not counted against the credential. The PSD then computes the power for each requested channel with $\respond$, using the AP's certified position and radius and the device class, stores the grant, and returns $gid$, the powers, the expiry $t_{\mathrm{exp}}$ at the end of $\tw$, and the first transmit deadline $t_{\mathrm{tx}}$. A query for the next epoch accepted during the last $W$ of the current one expires at the end of that next epoch, so a grant lasts at most $\tw+W$.

\textbf{Heartbeat and Grant Lifecycle (Steps~\squarenum{5} and~\squarenum{6}):} An SU may transmit from the moment it receives the grant until the current deadline $t_{\mathrm{tx}}$. Every $T_{\hb}$, it reveals the next chain value $v_i=H^{n_{\hb}-i}(g)$, commits to it with $gid$ and fresh $r_i$, obtains a PoL on $cm_i$ from the same AP, and sends $hb_i$, which carries no credential proof. The PSD rejects the heartbeat if the grant has expired or if the counter does not advance or exceeds $n_{\hb}$, and checks that hashing $v_i$ forward $i-i_{\mathrm{last}}$ times gives $v_{\mathrm{last}}$, which proves knowledge of $g$ and tolerates lost heartbeats. It then verifies the PoL, requires that it and the record come from the AP of the grant, recomputes the powers with $\respond$ so that a newly active PU takes effect at once, and sets $t_{\mathrm{tx}}$ to $t_{\mathrm{now}}+T_{\hb}+T_{\mathrm{stop}}$, capped at $t_{\mathrm{exp}}$. If a heartbeat fails or is not sent, transmission stops at $t_{\mathrm{tx}}$; leaving the AP has the same effect, since the SU can then obtain no PoL from it. A grant obtained up to $W$ before its epoch lasts up to $\tw+W$, so the chain holds $n_{\hb}=(\tw+W)/T_{\hb}$ values. Heartbeats of one grant are linked by $gid$, as renewal requires, but not to the query of the next epoch, which uses a new tag and chain.

\textbf{Relinquish (Step~\squarenum{7}):} To release a grant early, the SU sends the next chain value $v_{i+1}$ without a PoL, and the PSD deletes the grant if it hashes to $v_{\mathrm{last}}$; only the holder of $g$ can produce it. A new query, consuming one index, is needed at the next epoch, after a change of AP, or after a move beyond the regulator's distance.

\textbf{PU Side (Algorithm~\ref{Alg:PUprivacy}):} When a PU record is created or updated, $\registerpu$ rounds the protection radius up to a class, enlarges it by $R$, and shifts the center by a truncated planar Laplace vector of length at most $R$. $\sampleshift$ derives this vector from the seed $F_K(site\|\bar r)$, so a site keeps the same shift on every channel and at every PSD. $\respond$ computes, for each active PU on the requested channel, the clearance $d_j$ between the AP's attestation disk and the PU's virtual disk, refuses the channel if the disks touch, and otherwise caps the power at $h(d_j)$, returning the smallest cap.

%
\section{Security Analysis} \label{sec:security}

\looseness-1 We formalize the four goals of Section~\ref{subsec:securitygoals} as games between a challenger, who runs the honest parties of Algorithms~\ref{Alg:sparq} and~\ref{Alg:PUprivacy}, and a QPT adversary $\mathcal{A}$ with the capabilities of Section~\ref{subsec:threatmodel}. $\mathcal{A}$ controls all SUs and the network, obtains credentials from the CI on hidden secrets of its choice, and obtains PoLs from honest APs for devices it places at chosen distances, which $\range$ returns up to $e_\ap$ under the ranging assumption of Section~\ref{subsec:threatmodel}. It holds the state of the PSDs and receives from the APs what they sign or forward, but not their link-layer associations. The games and full proofs are given in the Appendix~\ref{sec:aapendix}; here we state the results and the reductions behind them. We assume that ML-DSA is EUF-CMA secure, and that the PQ-AC is knowledge-sound, so a witness for $\mathcal{R}_{\sparq}$ including the credential, $s$, and $b$ can be extracted from any accepting proof, and zero-knowledge, both in the random oracle model of its analysis~\cite{lyubashevsky2022lattice,argo2024practical} and used against QPT adversaries with classical oracle access. We further assume that decision LWR with binary secret (Definition~\ref{def:LWR}) is hard at the parameters of Table~\ref{tab:notation}, that $H$ is collision resistant, that $H$ and $H_{\mathbf{D}}$ are random oracles, and that $F_K$ is a PRF. $\mathsf{negl}(\lambda)$ denotes a negligible function and $\mathsf{Adv}^{\mathrm{X}}_{\mathcal{B}}(\lambda)$ the advantage of $\mathcal{B}$ against property X.

\begin{mylemma}[PU side]\label{lem:geo}
(i) For every PU record, the true protected disk ${\{x:|x-c_j|\le r^0_j\}}$ lies inside the released disk ${\{x:|x-c'_j|\le r_{v,j}\}}$, so for every SU within $\Delta_\ap$ of the AP the clearance from the true disk is at least the $d_j$ used by $\respond$. (ii) Let $M$ be $\registerpu$ with a uniformly random seed. For all centers $c_1,c_2$ with $|c_1-c_2|=d<R$, $M$ is $(\varepsilon,\delta(d))$-geo-indistinguishable with \vspace{-1mm}
\begin{equation}\label{eq:delta}
\delta(d)=\frac{\Lambda(R-d)-\Lambda(R)}{1-\Lambda(R)},\qquad \Lambda(x)=e^{-\varepsilon x}(1+\varepsilon x),\vspace{-1mm}
\end{equation}
\looseness-1 where $\Lambda(x)$ is the probability that an untruncated planar Laplace draw of parameter $\varepsilon$ is longer than $x$. (iii) The view of $\mathcal{A}$ over any number of queries, heartbeats, channels, and PSDs is a function of the released records alone, so the bound of (ii) covers the whole view. A site keeps one release while its center and radius class are unchanged, and records with distinct identifiers or radius classes are independent draws of $M$.
\end{mylemma}

Part~(i) follows from the triangle inequality with $|\Delta_j|\le R$ and $r_{v,j}=\bar r_j+R\ge r^0_j+R$. For~(ii), lines 1 to 6 of Algorithm~\ref{Alg:PUprivacy} draw a planar Laplace vector~\cite{andres2013geo} truncated to length $R$. Inside the disk of radius $R$, the densities at $c_1$ and $c_2$ differ by at most a factor $e^{\varepsilon d}$, and $\delta(d)$ is the mass of the crescent where only one of them is positive, so the bound is tight. For~(iii), $\respond$ reads only the released records and the inputs $\mathcal{A}$ chooses, geo-indistinguishability is preserved under post-processing, and the seed $F_K(site\|\bar r)$ depends on neither the channel nor the PSD. With the parameters of Table~\ref{tab:notation}, $\delta(100\,\mathrm{m})=8.8\times10^{-4}$ and $\delta(500\,\mathrm{m})=1.6\times10^{-2}$; since $\delta(d)$ grows as $d$ approaches $R$, $R$ is chosen larger than the distances the mechanism is meant to hide.

\begin{theorem}\label{thm:main}
Under the assumptions above, $\sparq$ provides (i) location assurance, with the advantage of any QPT $\mathcal{A}$ bounded by $(n_\ap+1)\,\mathsf{Adv}^{\mathrm{EUF\text{-}CMA}}_{\mathcal{B}}(\lambda)+\mathsf{Adv}^{\mathrm{CR}}_{\mathcal{C}}(\lambda)$, where $n_\ap$ is the number of certified APs; (ii) $k$-bounded querying, with advantage bounded by $\mathsf{Adv}^{\mathrm{PQAC\text{-}uf}}_{\mathcal{B}}(\lambda)$; (iii) SU anonymity and unlinkability against the PSDs and the network, with advantage bounded by $2\big(\mathsf{Adv}^{\mathrm{ZK}}_{\mathcal{B}}(\lambda)+\mathsf{Adv}^{\mathrm{LWR}}_{\mathcal{C}}(\lambda)\big)+\mathsf{negl}(\lambda)$; and (iv) $(\varepsilon,\delta(d))$-PU location privacy with $\delta(d)$ as in~\eqref{eq:delta}, up to $\mathsf{Adv}^{\mathrm{PRF}}_{\mathcal{B}}(\lambda)$, for any number of queries.
\end{theorem}

\noindent\textit{(i) Location assurance.} A PSD accepts a query or heartbeat only if its PoL has a valid certificate and signature, a current epoch and time, and a commitment that opens to the tag or chain value in the message (lines~15 and~29), and only if the record arrives over the backhaul of the AP named in the PoL (lines~14 and~30). That AP forwards a record only for the device whose commitment it attested and kept (lines~8, 13, and~26). A forged certificate is an ML-DSA forgery against $\pk'_\ci$, and a forged PoL is one against the key of the named AP, which the reduction guesses among $n_\ap$; a PoL used with a different opening of $cm$ yields a collision in $H$. Otherwise, the attesting AP measured the sending device within $\Delta_\ap-e_\ap$ (line~7) for this commitment, and every heartbeat repeats the check. A replayed PoL carries the same tag and fails line~16, and a device inside the disk that relays for one outside is the relay attack excluded in Section~\ref{subsec:threatmodel}.

\looseness-1\noindent\textit{(ii) $k$-bounded querying.} Every accepted tag is recorded at its single home PSD (lines~9 and~14), and the check of line~16 and the insertion of line~18 are atomic, so $n_c k+1$ queries accepted in one epoch from $n_c$ credentials carry $n_c k+1$ distinct tags with accepting proofs. Knowledge soundness extracts from each proof an issued credential, its secret $s$, a one-hot $b$, and $(\mathbf{e},\mathbf{c})$ satisfying~\eqref{eq:rtag}, so two of the queries share a pair $(s,j)$. Since $q/p$ divides $q$, the decomposition of $\mathbf{D}_{\tw,j}s \bmod q$ into $\tfrac{q}{p}tag+\mathbf{e}$ is unique, so the two queries carry the same tag and one of them was rejected. A win therefore requires an extraction failure, which is a PQ-AC forgery. The bound is additive under collusion: $n_c$ credentials yield at most $n_c k$ queries per epoch.

\looseness-1\noindent\textit{(iii) SU anonymity and unlinkability.} In every transcript of $\su_b$, the proof $\pi$ of line~12 is replaced by a simulated one (zero knowledge), and every tag by a uniform vector in $\mathbb{Z}_p^{m_t}$. These tags are LWR samples under distinct matrices $\mathbf{D}_{\tw,j}=H_{\mathbf{D}}(\tw\|j)$ with one binary secret, since each $(\tw,j)$ is used once (line~1). What remains, a uniform tag, the commitment $H(tag\|r)$ with fresh $r$, a fresh hash chain, and the AP's signatures, is identically distributed for both candidates, which share $A_D$, the AP, $\mathcal{C}$, and the timing by definition; repeating both steps for $\su_{1-b}$ gives the factor~2. The AP sees only $cm$, $cm_i$, and the timing, which are uniform and independent of the credential, tag, and grant, so an AP that does not collude with a PSD learns nothing beyond the link-layer identity it already holds. Heartbeats of one grant remain linked by $gid$ by design.

\noindent\textit{(iv) PU location privacy.} $\registerpu$ differs from $M$ in Lemma~\ref{lem:geo} only by the seed $F_K(site\|\bar r)$, from which the uniform variables of line~1 are derived through $H$, so an adversary without $K$ that distinguishes the two breaks the PRF. Lemma~\ref{lem:geo}(iii) extends the bound to the whole view for any number of queries, and Lemma~\ref{lem:geo}(i) ensures that no release permits a transmission the true record would refuse.

\looseness-1 These guarantees are conditional on the ranging assumption and exclude what Section~\ref{subsec:threatmodel} places out of scope. The $k$ bound is per credential, so a stolen credential keeps its $k$ queries per epoch until it expires, an exposure the CI limits through $exp$. Extending or releasing a grant requires a preimage of the last accepted chain value (line~28) and a fresh PoL from the AP of the grant (lines~29 and~30), so only the holder of the grant can keep it alive, and only while inside the AP's disk.
\section{Performance Evaluation} \label{sec:performance}
We measure the computation and communication cost of each step of Algorithms~\ref{Alg:sparq} and~\ref{Alg:PUprivacy}, test PU location privacy against an adversary that issues many queries, evaluate scalability, PU privacy, and SU utility in ns-3, and compare $\sparq$ with prior privacy-preserving DB-CRN schemes.

\vspace{-3mm}
\subsection{Configuration and Experimental Setup}
\label{subsec:Configuration}

\noindent\looseness-1 \textbf{Hardware and Libraries:} Cryptographic costs are measured on one core of an Intel Core i9-11900K at $3.50$~GHz with $64$~GiB of RAM, running Ubuntu $22.04$~LTS.  
Credential issuance and showing use the reference implementation of the PQ-AC~\cite{argo2024practical}\footnote{\url{https://github.com/Chair-for-Security-Engineering/lattice-anonymous-credentials}}, built without architecture-specific optimizations, and ML-DSA comes from liboqs~$0.15$~\cite{OQS}. The epoch tag, the commitments, the hash chain, and Algorithm~\ref{Alg:PUprivacy} are written in Python with NumPy, and the PU privacy simulation uses SciPy. Times are medians over at least $100$ runs and exclude network delays. The ranging exchange of Step~\squarenum{2} depends on the radio technology and is not benchmarked. The network experiments run in ns-3 with the 5G-LENA module and the parameters of Table~\ref{tab:sim}.

\noindent\looseness-1 \textbf{Parameters:} All components target $128$-bit classical security. The PQ-AC uses its authors' parameter set, whose showing proof is benchmarked with ten hidden $256$-bit attributes. $\sparq$ uses six of these slots, four for $s$ and one each for $exp$ and $class$, and adds $\mathcal{R}_{tag}$~\eqref{eq:rtag}, one linear and one quadratic equation over the committed witness with no new commitment, which the reference code does not implement. We report the measured showing and use, in all comparisons, an estimate for the full statement: the added witness is about $4\%$ of the showing witness, prover and verifier time grow linearly in it, and about two thirds of the proof depends on the witness, so the full statement costs at most $5\%$ more time and about $2$~KB more proof. ML-DSA is instantiated as ML-DSA-44 (NIST category~2), with $2420$-byte signatures and $1312$-byte public keys, and $H$ is SHA3-256, with hash outputs and random strings of $\lambda=256$ bits. The epoch tag uses $N=1024$, $q=2^{13}$, $p=2^{10}$, and $m_t=32$. In the core-SVP model~\cite{alkim2016post}, the primal and dual lattice attacks on it need a BKZ block size of at least $799$, i.e., $233$~bits of classical and $212$~bits of quantum security (see the Appendix~\ref{app:lwr} material), so the credential still sets the security level. The timers follow Table~\ref{tab:notation}. The PU mechanism uses $\varepsilon=6$/km and $R=1.5$~km with $r^0=1$~km. At this $\varepsilon$, two centers $200$~m apart are indistinguishable up to a factor $e^{\varepsilon d}\approx3.3$, below the factor~$4$ that Andrès et al.~\cite{andres2013geo} use at this distance, and $R=1.5$~km keeps $\delta(100\,\mathrm{m})$ below $10^{-3}$ (Lemma~\ref{lem:geo}).

\noindent\looseness-1 \textbf{Baseline:} Both PU privacy experiments compare $\sparq$ with fresh per-query noise, modeled on Zhang et al.~\cite{zhang2017bilateral}: each answer enlarges the PU's protection radius by fresh one-sided exponential noise. We omit its utility-maximization step, which does not affect the estimate of the PU center, and its SU location obfuscation, since $\sparq$ protects the SU through anonymity.

\noindent\looseness-1 \textbf{Metrics:} For each step of Algorithms~\ref{Alg:sparq} and~\ref{Alg:PUprivacy}, we report the running time per entity and the size of the message it produces. Scalability is measured by the protocol time, from the PoL request to the verification of the first heartbeat, and by the traffic lost. SU utility is measured by the admission rate, the fraction of SUs allowed to transmit in at least one query round, and by the service ratio, the throughput an SU obtains relative to its demand. PU privacy is measured by the error of an adversary that estimates a PU's true center from the answers to its queries or from the records of one site on several channels, and by the attack success rate (ASR), the fraction of estimates within $50$~m of the true center, the location accuracy the FCC requires of a CBSD~\cite{fcc_part96}. The comparison with prior schemes covers the computation of a spectrum query, the cost of location assurance, and the communication per query.


\begin{table}[t]
    \caption{ns-3 simulation parameters.}
    \label{tab:sim}
    \centering
    \footnotesize
    \renewcommand{\arraystretch}{1.1}
    \begin{tabular}{@{}ll@{}} \toprule
    \textbf{Parameter} & \textbf{Value} \\ \midrule
    
    Channel model & 3GPP TR 38.901 \\ \midrule
    
    \multicolumn{2}{@{}l}{\textit{Scalability (full factorial, one run each)}} \\
    Topology & 1 gNodeB, 1 PSD \\
    Mean SU inter-arrival time & 0.04--0.1~s (step 0.01), 0.2--1~s (step 0.1) \\
    
    Air / backhaul PER & 0.01\%, 0.1\%, 1\% \\
    Simulated time & 7--12~s (step 1~s) \\
    Transport & UDP, no retransmission \\
    Processing delay & 359~ms (SU), 178~ms (PSD) \\ \midrule
    \multicolumn{2}{@{}l}{\textit{PU privacy and SU utility (one factor at a time, 500 runs)}} \\
    Area & 10~km $\times$ 10~km \\
    SUs / PUs & 25 / 4 \\
    PU protection radius $r^0$ & 1~km \\
    SU throughput demand & 4~Mbps \\
    Query rounds & 10 \\
    $\varepsilon$ & 2, 4, 6, 8, 10 /km (baseline 6) \\
    $R$ & 1--10~km (baseline 1.5) \\
    \bottomrule
    \end{tabular}
\end{table}

\subsection{Experimental Results} \label{subsec:Performance}

\begin{table*}[t]
    \caption{Computational and communication cost of $\sparq$ (single core, medians).}
    \label{tab:computational}
    \centering
    \renewcommand{\arraystretch}{1.15}
    \setlength{\tabcolsep}{4pt}
    \footnotesize
    \begin{tabular}{@{}p{3.9cm}|p{1.05cm}|p{8.6cm}|p{2.2cm}|p{1.7cm}@{}} \toprule
     \textbf{Step} & \textbf{Entity} & \textbf{Operations} & \textbf{Time (ms)} & \textbf{Message (KB)} \\ \midrule
     \squarenum{1} PoL request & SU & $\tagg$: SHAKE expansion, product, rounding; commitment $H$ & $0.16$ & $0.04$ \\
     \squarenum{2} PoL generation & AP & ranging; ML-DSA sign & $0.04$ + ranging & $6.25$ \\
     \squarenum{3} Query & SU & chain head ($70\,H$); $\credprove$ & $0.04$ + $359.1$ & $87.9$ \\
     \squarenum{4} Query verification & PSD & 2 ML-DSA verify; $H$; table lookup; $\credverify$; $\respond$ per channel & $0.05$ + $178$ & $< 1$ \\
     \squarenum{5} Heartbeat & SU & chain value $H$; commitment $H$ & $< 0.01$ & $6.35$ / $2.57^{\dagger}$ \\
     \squarenum{6} Heartbeat verification & PSD & chain check $H$; ML-DSA verify; $\respond$ per channel & $0.03$ & $< 1$ \\
     \squarenum{7} Relinquish & SU, PSD & one $H$ each & $< 0.01$ & $0.06$ \\ \midrule
     $\registerpu$ (per record) & PSD & class rounding; PRF; seeded shift & $0.015$ & \\
     $\respond$ ($10^2$/$10^3$/$10^4$ records) & PSD & distance and clearance per active PU on the channel & $0.011$/$0.013$/$0.021$ & \\ \midrule
     Issuance (once per credential) & CI / SU & PQ-AC issuance & $203.7$ / $222.6$ & \\
     \bottomrule
    \end{tabular}
    \begin{minipage}{\linewidth}
    \footnotesize
    \vspace{+1mm}
    \textbf{Notes:} All values are measured; the full statement with $\mathcal{R}_{tag}$ adds at most $5\%$ to the showing time and about $2$~KB to its proof (Section~\ref{subsec:Configuration}). $H$ is one SHA3-256 evaluation ($< 1\,\mu$s). ML-DSA-44 signs in $0.041$~ms and verifies in $0.015$~ms. The PoL includes the AP certificate ($3.78$~KB); $^{\dagger}$a heartbeat may omit it, since the PSD stores the certificate with the grant. The query carries the PoL, the tag ($40$~B), its opening, the attributes, the channel list, the chain head, and the showing proof ($\le 81.5$~KB~\cite{argo2024practical}).
    \end{minipage}\vspace{-5mm}
\end{table*}

\vspace{-2mm}
\noindent\looseness-1 $\bullet$~\textbf{Computational Costs:} Table~\ref{tab:computational} gives the cost of each step. 
{\em (i) PoL (Steps~\squarenum{1} and~\squarenum{2}):} To compute its tag, the SU expands $\mathbf{D}_{\tw,j}$ from SHAKE-256 ($64$~KB of output), multiplies it by $s$ modulo $2^{13}$, and keeps the ten most significant bits of each of the $m_t=32$ coordinates. Most of the $0.16$~ms goes to the expansion. The AP's only cryptographic work is one ML-DSA signature.  
{\em (ii) Query (Steps~\squarenum{3} and~\squarenum{4}):} The credential showing dominates the step. It proves the credential, the expiry predicate, and $\mathcal{R}_{tag}$ in one proof, so the tag adds no second proof. The PSD runs the epoch, ownership, PoL, and table checks, including the two ML-DSA verifications (one if the certificate is cached), before $\credverify$, so a query that fails any of them is rejected in under $0.1$~ms. This bounds the cost of a flood of invalid queries. A query with a valid PoL and an invalid proof still costs one $\credverify$, but an AP issues at most two PoLs per device per $T_{\hb}$, so a device inside the disk can force at most two such verifications per minute, and a device outside it none. $\respond$ takes $11$ to $21\,\mu$s for $10^2$ to $10^4$ records, since it computes distances over the active records of one channel, independently of the SU. One PSD core thus serves about $5.6$ queries per second ($5.3$ for the full statement).  
{\em (iii) Heartbeat and relinquish (Steps~\squarenum{5} to~\squarenum{7}):} A heartbeat costs the SU two hashes, since it keeps the chain values computed in Step~\squarenum{3}, and the AP one signature. The PSD checks the chain with $i-i_{\mathrm{last}}$ hashes, verifies one signature, and reruns $\respond$. The $60$ heartbeats of an epoch cost the PSD about $1.8$~ms, $1\%$ of one credential verification, and the SU under $1$~ms. $\sparq$ can therefore re-check PU activity every minute with one credential proof per hour.  
{\em (iv) PU side and issuance:} A PU record is registered once per record and per update, not per query, so the PU privacy mechanism adds nothing to the query path beyond $\respond$. Issuance runs once per credential and is excluded from the per-query figures.  
{\em (v) End to end:} One spectrum query, from the PoL request to the grant, costs about $560$~ms of computation plus the ranging exchange. This is a computation budget; latency with network transfer and queueing is evaluated in Section~\ref{subsec:simulation}.

\noindent\looseness-1 $\bullet$~\textbf{Communication Overhead:}
{\em (i) PoL:} The request carries the commitment and the epoch ($36$~B). The PoL consists of the AP certificate ($3776$~B), the signature ($2420$~B), and the identifier, epoch, time, and nonce ($52$~B).
{\em (ii) Query:} The query is about $90$~KB, dominated by the showing proof. Its size is fixed by the PQ-AC parameters and does not grow with the number of PSDs, APs, PU records, or SUs. The grant response is under $1$~KB: the grant identifier, one power value per requested channel, and the expiry time. The SU's coordinates are never sent.
{\em (iii) Heartbeat:} The $60$ heartbeats of an epoch total $154$~KB when the certificate is sent once per grant, or $381$~KB with it, against one $90$~KB query.
{\em (iv) Scaling:} All message sizes are independent of the database size and the number of SUs. The only state that grows is the PSD's tag table, at $40$~B per accepted query, which is discarded at the end of the epoch.


\noindent\looseness-1 $\bullet$~\textbf{PU Location Privacy:} We first test the mechanism against an adversary that solves the geometry exactly. The PU sits at the origin with $r^0=1$~km. The adversary queries from $n$ positions drawn uniformly at $2$ to $8$~km from it, observes the clearance that $\respond$ returns at each, and estimates the center, over $200$ trials per setting. Against the baseline, with noise of the mean used by Zhang et al., it fits the center by maximum likelihood. Its median error falls from $1.20$~km at $n=4$ to $0.18$, $0.041$, and $0.009$~km at $n=16$, $64$, and $256$, roughly as $1/n$, since each answer is a fresh noisy measurement of the same center. Against $\sparq$, it recovers the released center exactly, so its error is the length of the shift. This error stays at $0.27$ to $0.29$~km for every $n$ from $4$ to $256$, matching the median shift length of $0.28$~km and Lemma~\ref{lem:geo}(iii). A second attack averages the released centers of a site registered on several channels. With an independent shift per record, the median error would fall to $0.22$, $0.16$, and $0.09$~km at $2$, $4$, and $16$ records. With the seeded shift of $\registerpu$, all records carry the same shift, and the error stays at $0.26$ to $0.28$~km. The price is a larger protection disk: with $R=1.5$~km, the area closed to SUs grows by $\pi\big((r^0+R)^2-(r^0)^2\big)=16.5$~km$^2$. $R=1$~km would cut this to $9.4$~km$^2$, but raise $\delta(100\,\mathrm{m})$ from $8.8\times10^{-4}$ to $1.2\times10^{-2}$.

\noindent\looseness-1 $\bullet$~\textbf{Qualitative Comparison with SOTA:} Table~\ref{tab:comparison} compares $\sparq$ with prior privacy-preserving DB-CRN schemes. Prior work protects one side at a time. It protects the SU through homomorphic encryption~\cite{salama2019trading,salami2017location} or private information retrieval over replicated databases~\cite{troja2014leveraging,grissa2019location,grissa2021anonymous}, or the PU through perturbation of the database or its answers~\cite{li2018preserving,liu2019dpavatar,zhang2017bilateral}. Schemes that verify the SU's location rely on a dedicated server or the AP under classical assumptions~\cite{li2015privacy,xin2016privacy,darzi2025slap}, and none bounds how often an anonymous SU may query. Among post-quantum schemes, PACDoSQ~\cite{darzi2024privacy} and QPADL~\cite{darzi2026qpadl} protect the SU with PIR and onion routing over several databases and offer no PU privacy. QPADL adds AP-attested location proofs based on a linkable ring signature, together with puzzle-based DoS defense. Its window pseudonyms, however, are not bound to a credential, so it does not bound the queries of one SU. QLAP~\cite{darzi2026qlap} introduced AP-attested location proofs under post-quantum assumptions. It relied on a ring signature for the proof, left the query rate unbounded, and did not protect PU records. $\sparq$ uses one logical database and the existing APs. One lattice-based credential gives it anonymous authentication and a per-epoch query bound, a standard signature gives it location assurance, and the PU records are protected with a bound that does not depend on the number of queries, all under M-LWE, M-SIS, LWR, and the security of ML-DSA.

\begin{table*}[t]
    \caption{Qualitative comparison with privacy-preserving DB-CRN schemes.}
    \label{tab:comparison}
    \centering
    \renewcommand{\arraystretch}{1.1}
    \footnotesize
    \begin{tabular}{|@{}c@{}|@{}c@{}|@{}c@{}|@{}c@{}|@{}c@{}|@{}c@{}|@{}c@{}|@{}c@{}|} \hline
     \multirow{2}{*}{\textbf{Scheme}} & \multirow{2}{*}{\textbf{Setting}} & \textbf{Security} & \textbf{SU Privacy} & \textbf{PU Privacy} & \textbf{SU Anonymity} & \textbf{Location} & \textbf{PQ} \\
     & & \textbf{Assumption} & \textbf{Mechanism} & \textbf{Mechanism} & \textbf{Mechanism} & \textbf{Verification} & \textbf{Ready} \\ 
     
     \hline\hline
     
     \textit{Salama et al.}~\cite{salama2019trading} & \textit{1-DB} & \textit{DCRA, factoring} & \textit{Paillier HE} & \textit{Paillier HE} & $\boldsymbol{\xmark}$ & $\boldsymbol{\xmark}$ & $\boldsymbol{\xmark}$ \\\hline
     
     \textit{Salami et al.}~\cite{salami2017location} & \textit{1-DB} & \textit{Paillier (DCRA / factoring)} & \textit{Paillier HE} & \textit{Paillier HE} & $\boldsymbol{\xmark}$ & \textit{Encrypted Distance} & $\boldsymbol{\xmark}$\\\hline
     
     \textit{PriDSA}~\cite{li2018preserving} & \textit{1-DB} & \textit{Pairing (AFGH, EDBDH)} & $\boldsymbol{\xmark}$ & \textit{Homomorphic PRE} & $\boldsymbol{\xmark}$ & $\boldsymbol{\xmark}$ & $\boldsymbol{\xmark}$\\\hline
     
     \textit{DPavatar}~\cite{liu2019dpavatar} & \textit{1-DB} & \textit{$\varepsilon$-DP} & $\boldsymbol{\xmark}$ & \textit{Real-time DP} & $\boldsymbol{\xmark}$ & $\boldsymbol{\xmark}$ & $\boldsymbol{\xmark}$\\\hline
     
     \textit{Zhang et al.}~\cite{zhang2017bilateral} & \textit{1-DB} & \textit{$\varepsilon$-DP, Laplace, Exponential} & \textit{Geo-Ind.} & \textit{$\varepsilon$-DP (Exponential)} & $\boldsymbol{\xmark}$ & $\boldsymbol{\xmark}$ & $\boldsymbol{\xmark}$\\\hline
     
     \textit{Troja et al.}~\cite{troja2014leveraging} & \textit{1-DB} & \textit{IT-PIR, DL (AV-net)} & \textit{P2P, PIR, AV-net} & $\boldsymbol{\xmark}$ & \textit{AV-net (GA)} & $\boldsymbol{\xmark}$ & $\boldsymbol{\xmark}$\\\hline
     
     \textit{Li et al.}~\cite{li2015privacy} & \textit{1-DB} & \textit{DL, CDH, ElGamal} & \textit{ElGamal, Grid-based PPT} & $\boldsymbol{\xmark}$ & \textit{Pseudonym} & \textit{AP + PPT} & $\boldsymbol{\xmark}$\\\hline
     
     \textit{Xin et al.}~\cite{xin2016privacy} & \textit{1-DB} & \textit{QRA, RSA, AES} & \textit{QRA query hiding} & $\boldsymbol{\xmark}$ & \textit{Ring.Sig} & \textit{AP + Ring.Sig} & $\boldsymbol{\xmark}$\\\hline
     
     \textit{Grissa et al.}~\cite{grissa2019location} & \textit{Multi-DB} & \textit{IT, RSC, PRG} & \textit{PIR (3 variants)} & $\boldsymbol{\xmark}$ & $\boldsymbol{\xmark}$ & $\boldsymbol{\xmark}$ & \textit{Partial}\\\hline
     
     \textit{Zeng et al.}~\cite{zeng2019efficient} & \textit{1-DB} & \textit{DL/CDH} & \textit{Pseudo-ID, ECC-Auth} & $\boldsymbol{\xmark}$ & \textit{Pseudo-ID} & $\boldsymbol{\xmark}$ & $\boldsymbol{\xmark}$ \\\hline
     
     \textit{TrustSAS}~\cite{grissa2021anonymous} & \textit{Multi-DB} & \textit{IT, RSA} & \textit{PIR} & $\boldsymbol{\xmark}$ & \textit{EPID-AC} & $\boldsymbol{\xmark}$ & $\boldsymbol{\xmark}$ \\\hline
     
     \multirow{2}{*}{\textit{SLAP}~\cite{darzi2025slap}} & \multirow{2}{*}{\textit{1-DB}} & \multirow{2}{*}{\textit{DDH, q-SDH, RSA}} & \multirow{2}{*}{\textit{DAC, ZKPoK}} & \multirow{2}{*}{$\boldsymbol{\xmark}$} & \multirow{2}{*}{\textit{DAC}} & \textit{AP + Group.Sig} & \multirow{2}{*}{$\boldsymbol{\xmark}$} \\
     & & & & & & \textit{ND + DBP} & \\\hline
     
     \textit{PACDoSQ}~\cite{darzi2024privacy} & \textit{Multi-DB} & \textit{IT, M-LWE, SHA-256} & \textit{PIR, SS} & $\boldsymbol{\xmark}$ & \textit{PQ-Tor} & $\boldsymbol{\xmark}$ & $\boldsymbol{\cmark}$\\\hline

     \multirow{2}{*}{\textit{QPADL}~\cite{darzi2026qpadl}} & \multirow{2}{*}{\textit{Multi-DB}} & \multirow{2}{*}{\textit{IT, M-LWE, M-SIS}} & \multirow{2}{*}{\textit{PIR, PQ-Tor}} & \multirow{2}{*}{$\boldsymbol{\xmark}$} & \textit{PQ-Tor} & \textit{AP + PQ-LRS} & \multirow{2}{*}{$\boldsymbol{\cmark}$} \\
     & & & & & \textit{Window pseudonym} & \textit{RSS/RTT} & \\\hline
     
     \textit{QLAP}~\cite{darzi2026qlap} & \textit{1-DB} & \textit{M-LWE, M-SIS} & \textit{PQ-AC} & $\boldsymbol{\xmark}$ & \textit{PQ-AC} & \textit{AP + PQ-LRS} & $\boldsymbol{\cmark}$\\\hline
     
     $\sparq$ & \textit{1-DB} & \textit{M-LWE, M-SIS, LWR} & \textit{PQ-AC, region query} & \textit{Geo-Ind. record} & \textit{PQ-AC, $k$-bounded tag} & \textit{AP + ML-DSA} & $\boldsymbol{\cmark}$\\ \hline
    \end{tabular}
\begin{minipage}{\linewidth}
\footnotesize
\vspace{+1.5mm}
    \looseness-1 \textbf{Abbreviations:} DCRA: Decisional Composite Residuosity Assumption; HE: Homomorphic Encryption; PRE: Proxy Re-Encryption; AFGH: Ateniese--Fu--Green--Hohenberger proxy re-encryption; EDBDH: External Diffie--Hellman Bilinear Diffie--Hellman assumption; DDH: Decisional Diffie--Hellman; q-SDH: q-Strong Diffie--Hellman; DL: Discrete Logarithm; CDH: Computational Diffie--Hellman; QRA: Quadratic Residuosity Assumption; IT: Information-Theoretic security; PIR: Private Information Retrieval; RSC: Reed--Solomon Codes; PRG: Pseudorandom Generator; SS: Secret Sharing; ECC: Elliptic Curve Cryptography; DP: Differential Privacy; Geo-Ind.: Geo-Indistinguishability; P2P: Peer-to-Peer; GA: Group Anonymity; AV-net: Anonymous Veto Network; PPT: Private Proximity Testing; DAC: Delegatable Anonymous Credential; ZKPoK: Zero-Knowledge Proof of Knowledge; EPID-AC: Enhanced Privacy ID Anonymous Credential; PQ-Tor: Post-Quantum Onion Routing; M-LWE: Module Learning With Errors; M-SIS: Module Short Integer Solution; LWR: Learning With Rounding; PQ-LRS: Post-Quantum Linkable Ring Signature; ND: Nearby Device; DBP: Distance-Bounding Protocol; RSS: Received Signal Strength; RTT: Round-Trip Time.
    \textbf{Symbols:} $\boldsymbol{\cmark}$ post-quantum ready; $\boldsymbol{\xmark}$ not supported; \textit{Partial}: only part of the scheme is post-quantum.
    \textbf{Note:} ``Security Assumption'' is the primary cryptographic or formal privacy foundation of the scheme. ``PQ Ready'' means the whole construction, not only a component, is secure against quantum adversaries.
\end{minipage}
\vspace{-6mm}
\end{table*}

\noindent\looseness-1 $\bullet$~\textbf{Analytical Comparison with SOTA:} 
\textit{(i) Query cost:} $\sparq$ completes a query, including the PoL, in about $560$~ms of computation, with one credential proof and a plain signature. This is $59\%$ below PACDoSQ~\cite{darzi2024privacy} ($1373.6$~ms for PIR over replicated databases and onion routing) and $42\%$ below QLAP~\cite{darzi2026qlap} ($957.3$~ms for a credential proof and a ring signature in the PoL phase and a second credential proof in the query). QPADL~\cite{darzi2026qpadl} has no single per-query cost, since its cost depends on the database size, the PIR variant, and the puzzle difficulty. On the same CPU, its location proof costs $82.71$~ms and its client puzzle $38.94$ to $316.56$~ms, and building its onion-routing circuit takes about $300$~ms, all before any PIR retrieval. The classical SLAP~\cite{darzi2025slap} is faster at $78.6$~ms, but offers no post-quantum security. Renewals within the epoch, which no other scheme provides, cost under $0.1$~ms.  
\textit{(ii) Location assurance:} The PoL of $\sparq$ costs the SU and the AP together $0.2$~ms plus the ranging exchange. The PoL costs $82.71$~ms in QPADL, $107.2$~ms in SLAP, $210$~ms in Li et al.~\cite{li2015privacy}, $430.1$~ms in Xin et al.~\cite{xin2016privacy}, and $489.1$~ms in QLAP. Of these, only QPADL, QLAP, and $\sparq$ are post-quantum, and only $\sparq$ renews the proof at every heartbeat. Like QPADL, QLAP, and SLAP, and unlike Li et al., $\sparq$ needs no dedicated location-verification server.  
\textit{(iii) Communication per query:} A $\sparq$ query is about $90$~KB, dominated by the credential proof, against $148$ to $220$~KB for the two proofs and the ring signature of QLAP. The PIR-based schemes transfer $125$~KB (RAID-LP-Chor), $605.9$~KB (PACDoSQ), $753$~KB (LP-Chor), and $6000$~KB (LP-Goldberg)~\cite{grissa2019location,darzi2024privacy}, and TrustSAS~\cite{grissa2021anonymous} about $1250$~KB. QPADL retrieves a block of under $50$~KB from each database, and its PoL carries an $18$ to $20$~KB ring signature. The classical SLAP query is $3.1$~KB; the gap to $\sparq$ is the size of a lattice-based credential proof. Heartbeats add $2.57$ to $6.35$~KB per minute, which no compared scheme supports.

\subsection{Network Simulation} \label{subsec:simulation}

\begin{figure}[t]
    \centering
    \captionsetup[subfloat]{captionskip=1pt,farskip=2pt}
    \subfloat[Protocol time vs.\ mean SU inter-arrival time]{\includegraphics[width=0.92\linewidth,trim=0 12pt 0 0,clip]{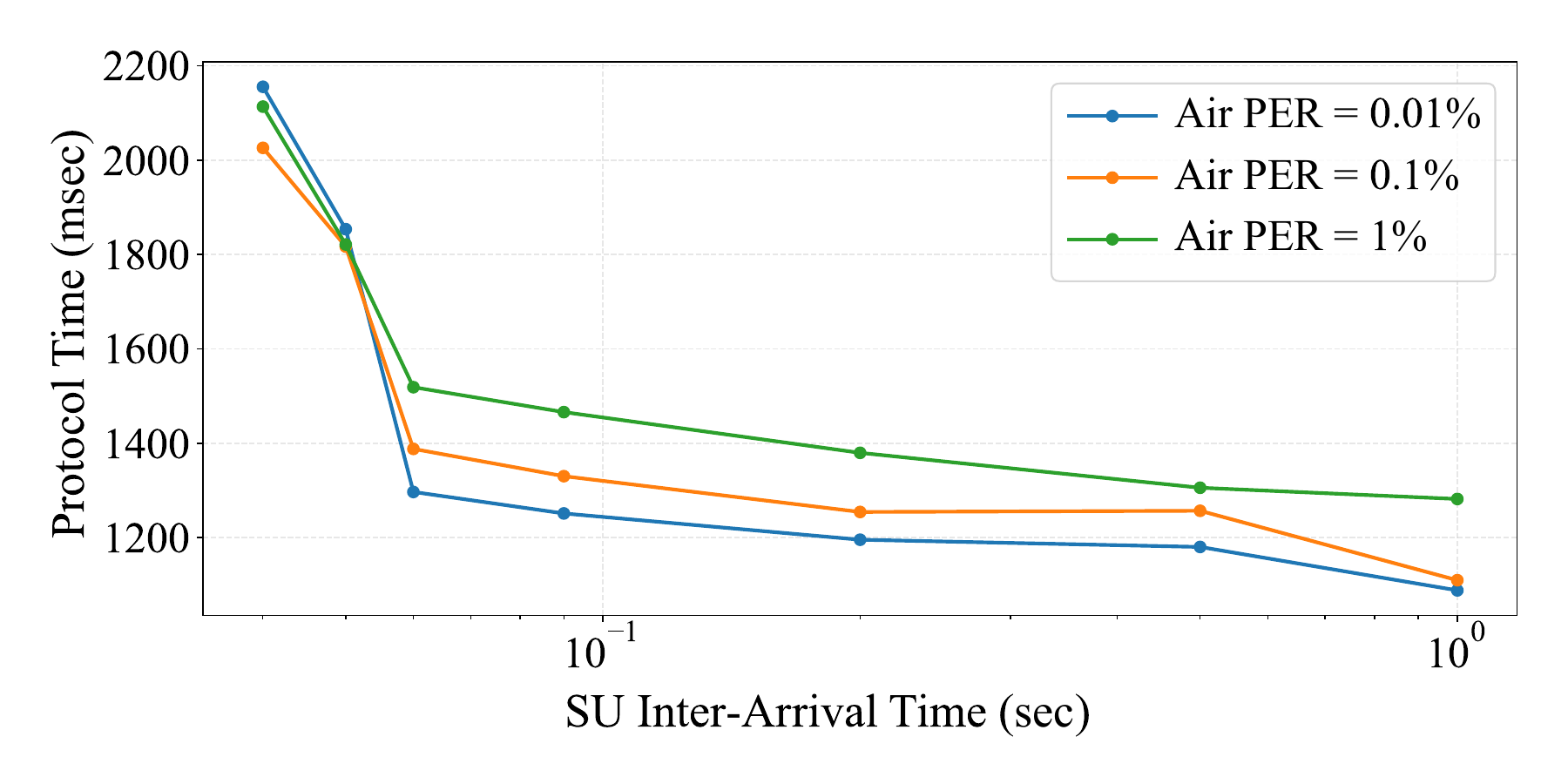}\label{fig:scalability-protocol-time}}

    \subfloat[Traffic lost vs.\ air and backhaul PER]{\includegraphics[width=0.92\linewidth,trim=0 12pt 0 0,clip]{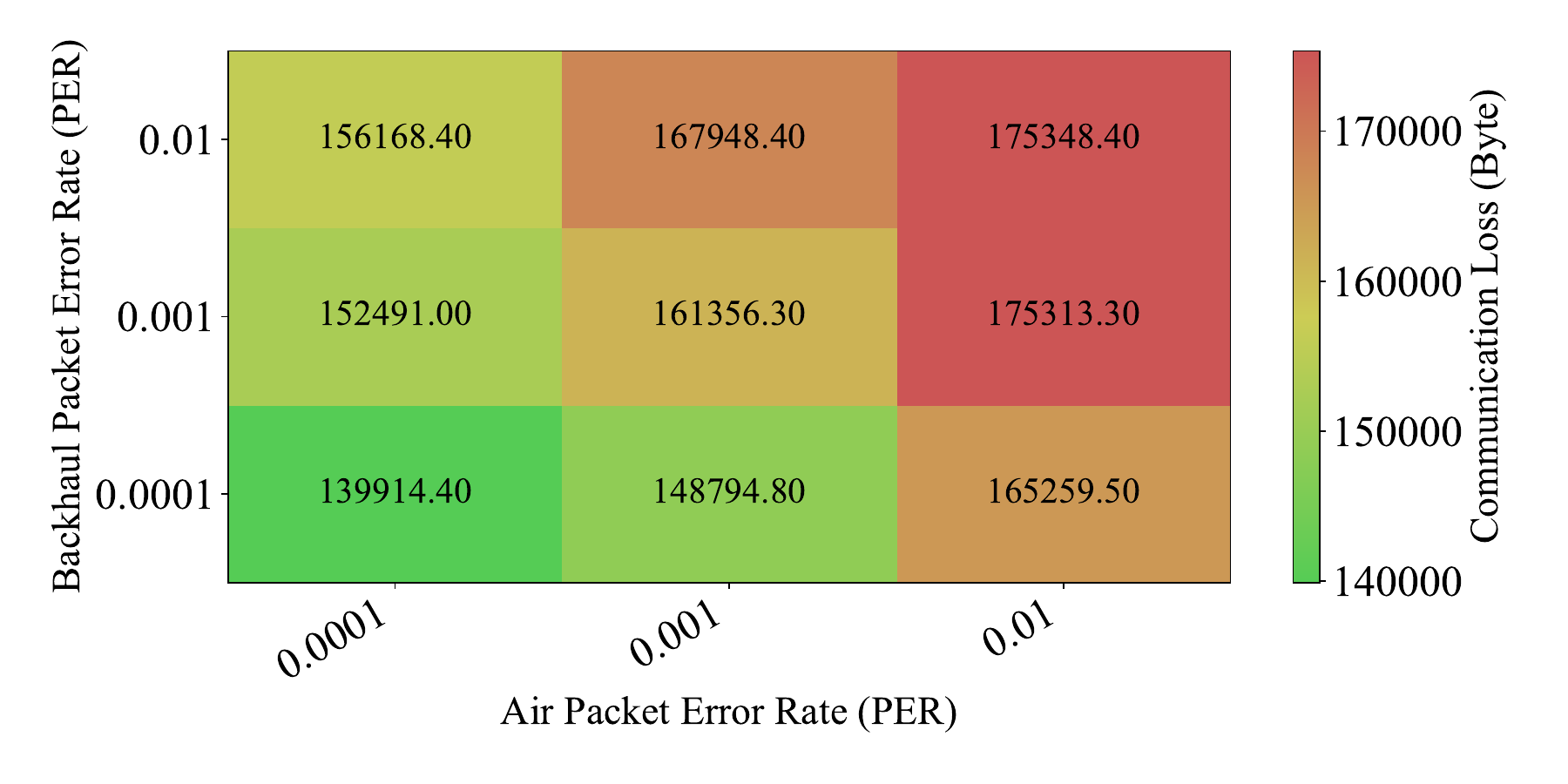}\label{fig:scalability-communication-loss}} \vspace{-2mm}
    \caption{Scalability of $\sparq$.}
    \label{fig:scalability-analysis}
    \vspace{-1mm}
\end{figure}


\noindent\looseness-1 $\bullet$~\textbf{Scalability:} SUs arrive as a Poisson process and run the protocol with the measured costs of Table~\ref{tab:computational} applied as processing delays (Table~\ref{tab:sim}). UDP does not retransmit, so the reported latency is a lower bound and the loss an upper bound for a TCP-based TLS deployment. Fig.~\ref{fig:scalability-protocol-time} shows that the protocol time stays between $1.1$ and $1.5$~s for a mean inter-arrival time down to $0.06$~s. This is about $0.54$~s of computation plus network transfer. The protocol time rises to $1.8$ to $2.2$~s at $0.05$ to $0.04$~s, where the simulated cell saturates at $20$ to $25$ new SUs per second. A deployment must also provision PSD verification at this rate. One core verifies about $5.6$ queries per second (Section~\ref{subsec:Performance}), so $20$ queries per second need four cores. Fig.~\ref{fig:scalability-communication-loss} shows that $140$ to $175$~KB of the roughly $5$~MB exchanged per run, i.e., $2.8\%$ to $3.5\%$, is lost, mostly through congestion, and raising the PER from $0.01\%$ to $1\%$ adds at most $0.7$ percentage points. The air PER matters more than the backhaul PER, since the air interface carries every step of the protocol, whereas the PoL exchange never reaches the backhaul.

\begin{figure*}[t]
    \centering
    \subfloat[SU admission rate]{\includegraphics[width=0.31\textwidth]{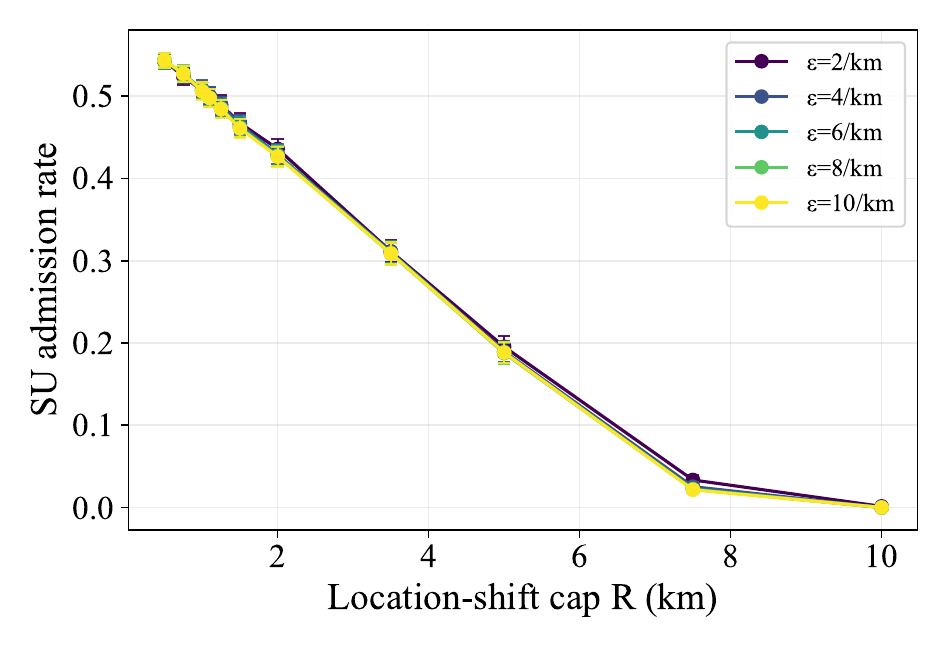}\label{fig:sparq-SU-admission-rate}}
    \hfill
    \subfloat[PU localization error]{\includegraphics[width=0.31\textwidth]{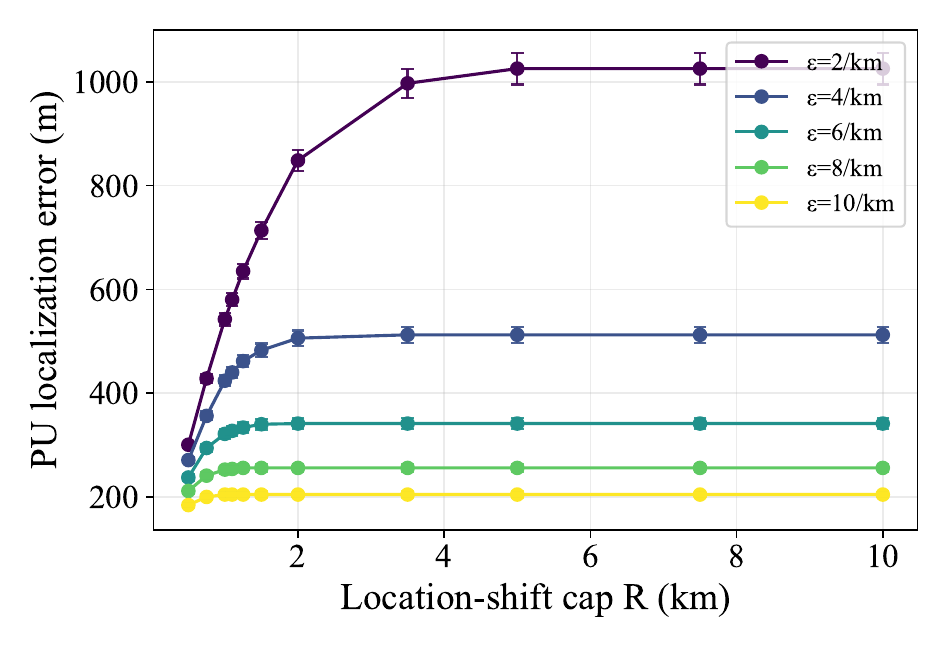}\label{fig:sparq-PU-privacy}}
    \hfill
    \subfloat[Attack success rate (ASR)]{\includegraphics[width=0.31\textwidth]{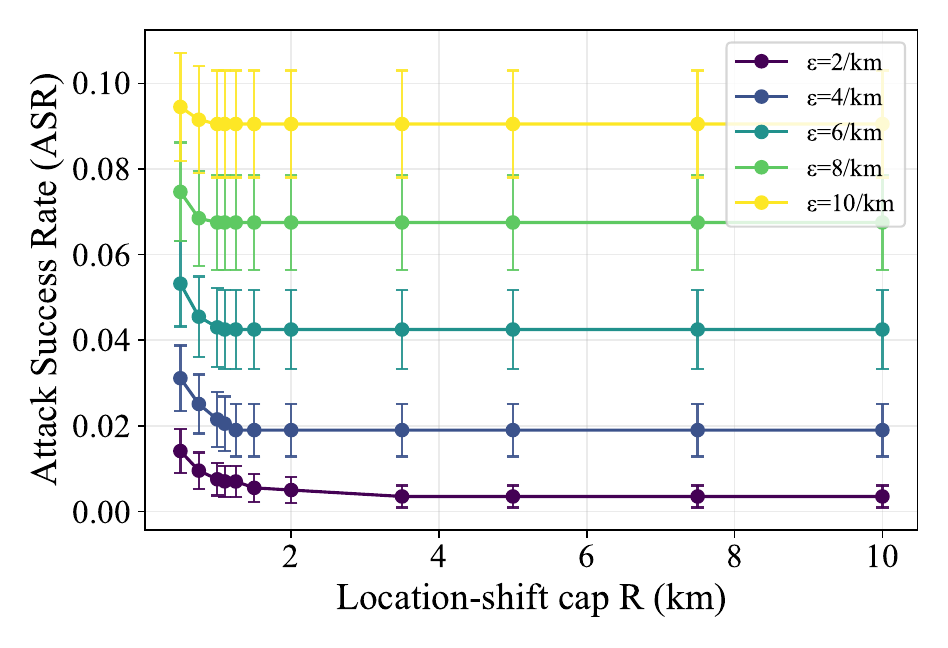}\label{fig:sparq-PU-ASR}}
    \caption{Sensitivity of $\sparq$ to $\varepsilon$ and $R$ (means over $500$ runs).}
    \label{fig:sparq-sensitivity-analysis}
    \vspace{-1em}
\end{figure*}

\noindent\looseness-1 $\bullet$~\textbf{Parameter Sensitivity:} Fig.~\ref{fig:sparq-sensitivity-analysis} varies $\varepsilon$ and $R$. The admission rate (Fig.~\ref{fig:sparq-SU-admission-rate}) does not depend on $\varepsilon$, since $\varepsilon$ moves the released center but does not change the size of the released disk. It falls linearly as $R$ grows, below $45\%$ beyond $R=1.5$~km. The localization error (Fig.~\ref{fig:sparq-PU-privacy}) grows as $\varepsilon$ decreases and $R$ increases, up to about $1000$~m at $\varepsilon=2$/km and $R=3.5$~km. It gains less from $R=1.5$ to $3.5$~km than from $1$ to $1.5$~km, since the truncation rarely binds once $R$ exceeds a few multiples of $1/\varepsilon$. The ASR (Fig.~\ref{fig:sparq-PU-ASR}) stays below $10\%$ in all settings and at most about $4\%$ for $\varepsilon\le6$/km and $R\ge1.5$~km. This matches the probability that the shift is shorter than $50$~m, which is $3.7\%$ at $\varepsilon=6$/km. The choice of Section~\ref{subsec:Configuration}, $\varepsilon=6$/km and $R=1.5$~km, therefore keeps the ASR near $4\%$ and the admission rate at about $45\%$. A smaller $\varepsilon$ raises the localization error further at no visible utility cost, but weakens the formal guarantee: at $\varepsilon=2$/km, $\delta(100\,\mathrm{m})$ rises from $8.8\times10^{-4}$ to $0.040$.

\begin{figure}[t]
    \centering
    \subfloat[PU localization error]{\includegraphics[width=0.49\linewidth]{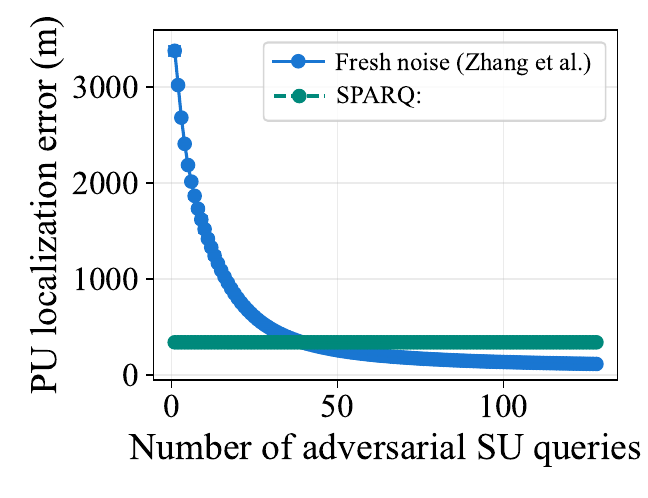}\label{fig:pu-localization-vs-queries}}
    \hfill
    \subfloat[Attack success rate]{\includegraphics[width=0.49\linewidth]{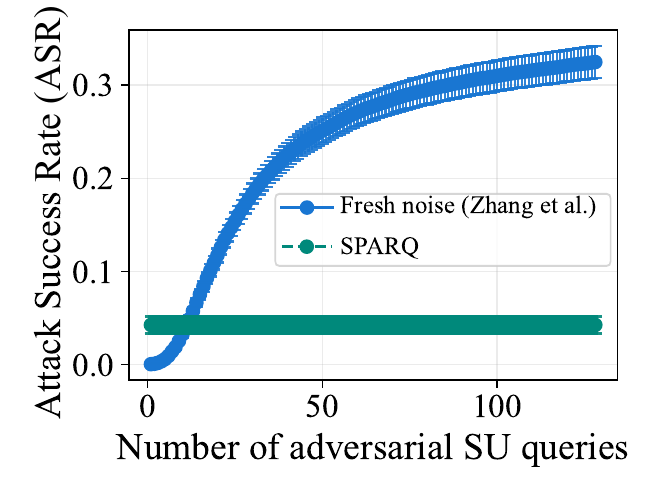}\label{fig:asr-vs-queries}}
    \caption{PU privacy of $\sparq$ and fresh noise against the number of adversarial queries.}
    \label{fig:num-queries}
\end{figure}

\noindent\looseness-1 $\bullet$~\textbf{PU Privacy against Query Count:} Fig.~\ref{fig:num-queries} compares $\sparq$ with fresh noise as the number of adversarial queries grows. Under fresh noise, the localization error is about $1500$~m at $10$ queries and falls roughly as the inverse of the number of queries, to about $200$~m at $60$ (Fig.~\ref{fig:pu-localization-vs-queries}). At $60$ queries, the mean ASR reaches $30\%$ and the maximum $65\%$ (Fig.~\ref{fig:asr-vs-queries}). Under $\sparq$, the error stays near $350$~m and the mean ASR near $3\%$ for any number of queries, as Lemma~\ref{lem:geo}(iii) predicts. This mean error is close to the mean shift length of $0.33$~km, just as the error of Section~\ref{subsec:Performance} matches the median. The fresh-noise errors are larger than in Section~\ref{subsec:Performance}, whose adversary solves the geometry exactly, but they fall at the same rate.

\begin{figure*}[t]
    \centering
    \subfloat[Service ratio vs.\ number of PUs]{\includegraphics[width=0.31\textwidth]{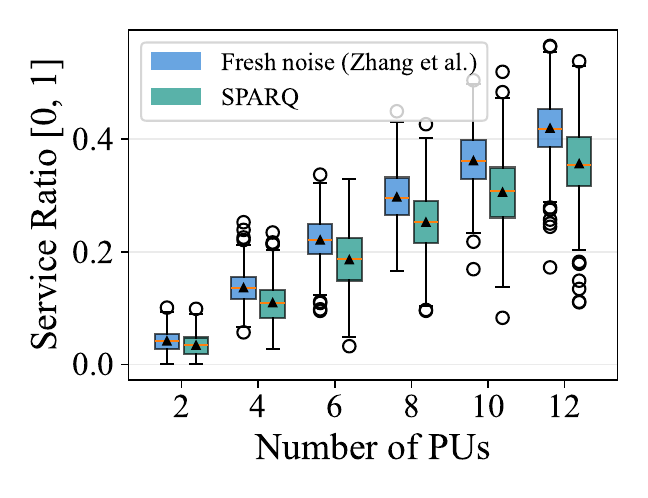}\label{fig:utility-vs-PU}}
    \hfill
    \subfloat[Service ratio vs.\ number of SUs]{\includegraphics[width=0.31\textwidth]{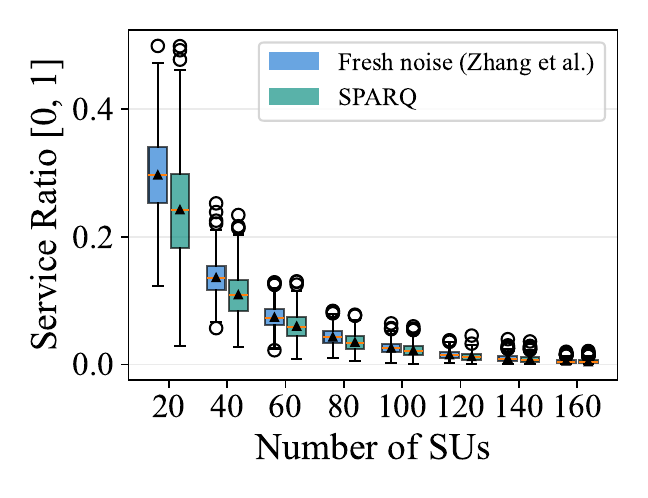}\label{fig:utility-vs-SU}}
    \hfill
    \subfloat[Admission rate vs.\ side of the area]{\includegraphics[width=0.31\textwidth]{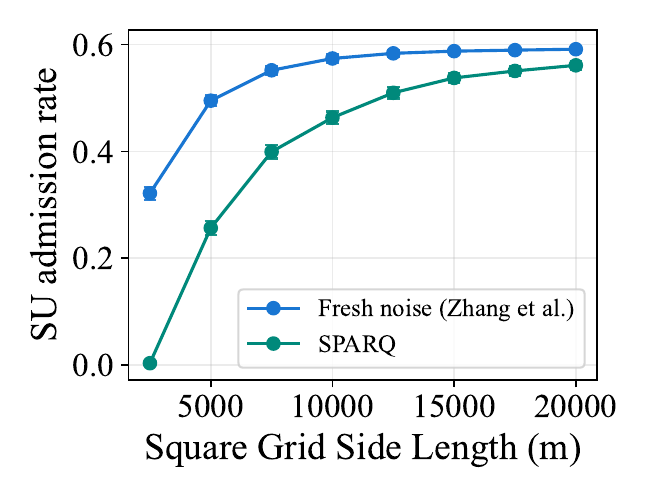}\label{fig:SU-admission-vs-grid-length}}
    \caption{SU utility of $\sparq$ and fresh noise.}
    \label{fig:sparq-SU-utility}
    \vspace{-4mm}
\end{figure*}

\noindent\looseness-1 $\bullet$~\textbf{SU Utility:} Fig.~\ref{fig:sparq-SU-utility} shows the cost of this guarantee in SU utility. Both schemes serve SUs better as the number of PUs grows (Fig.~\ref{fig:utility-vs-PU}), since more PUs also bring more bandwidth for SUs to use. They serve SUs worse as the number of SUs grows (Fig.~\ref{fig:utility-vs-SU}), since more SUs compete for the same spectrum. Fresh noise achieves a higher mean service ratio, since $\sparq$ enlarges the protection disk by the fixed margin $R$ at every query. The gap shrinks as SUs are added and is negligible beyond $80$ SUs, where competition among SUs, rather than the protection disk, limits throughput. Against the side of the area (Fig.~\ref{fig:SU-admission-vs-grid-length}), fresh noise also admits more SUs, but the gap narrows as the area grows and SUs spread out. The utility cost of $\sparq$ thus falls in larger, sparser deployments, and it buys a PU privacy bound that does not erode with the number of queries.

\section{Conclusion} \label{sec:conclusion} 
We presented $\sparq$, a PQ spectrum access scheme for DB-CRNs that protects both SUs and PUs and provides location assurance within the message sequence and timers of CBRS. Each credential yields at most $k$ unlinkable queries per epoch through an epoch tag proven inside one credential showing, a certified AP attests the SU's presence with one ML-DSA signature so the database never receives coordinates, and PU records are released once with a geo-indistinguishability bound that does not depend on the number of queries. We proved these properties by game-based reductions and showed through implementation and simulation that a query costs 42\% to 59\% less than prior PQ schemes, heartbeats add negligible database cost, and more queries do not improve an adversary's estimate of a PU's position. Future work includes distance bounding against relay attacks on ranging and conditional anonymity for misbehaving SUs.


\section*{Acknowledgments}
This work was co-funded by the SNSF and the NSF in the framework of the SATUQ project (SNSF Grant No. 10000409; NSF ECCS-2444615).

\appendix \label{sec:aapendix}
\makeatletter\def\p@subsection{}\makeatother 
\section{Security Model and Full Proofs}\label{app:proofs}
This appendix gives the game-based security model and the complete proofs for Section~\ref{sec:security}, and the configuration of the lattice parameter estimate of Section~\ref{subsec:Configuration}. Definitions local to the appendix are numbered A1 to A4. $\lambda$ is the security parameter, $\mathsf{negl}(\lambda)$ a negligible function, and $\mathsf{Adv}^{\mathrm{X}}_{\mathcal{B}}(\lambda)$ the advantage of $\mathcal{B}$ against property X. All adversaries are quantum polynomial time (QPT). $H$ and $H_{\mathbf{D}}$ are random oracles; where a reduction programs an oracle, it does so for a classical adversary, which is the model in which the PQ-AC scheme and its proof system are analyzed~\cite{argo2024practical,lyubashevsky2022lattice}. The reductions call the knowledge extractor and the zero-knowledge simulator of the PQ-AC as black boxes, so any extension of those two components to quantum oracle access carries over to our bounds without change. Under the ranging assumption of Section~\ref{subsec:threatmodel}, $\range$ returns the true distance of the device taking part in the exchange up to the ranging accuracy $e_\ap$.

\subsection{Security Model}\label{app:model}
The oracles available to the adversary $\mathcal{A}$ in every game are the following.
\begin{itemize}[leftmargin=*]
\item $\mathcal{O}_{\mathrm{Issue}}(s)$: the challenger runs the CI side of $\issue$ with $\mathcal{A}$ as the user, on attributes $A=(class,exp)$ set by the CI and a hidden tag secret $s$ that $\mathcal{A}$ chooses, commits to, and proves binary, and returns nothing beyond the protocol messages.
\item $\mathcal{O}_{\mathrm{PoL}}(\id_\ap,cm,\tw,d)$: the honest AP $\id_\ap$ runs $\polgen(\sk_\ap,cm,\tw)$ with $\range$ returning $d$ for a device under the link-layer identity $\mathcal{A}$ names, subject to the limit of two PoLs per device per $T_{\hb}$ (line~5 of Algorithm~\ref{Alg:sparq}), keeps $cm$ for that device for $T_{\pol}$ (line~8), and returns the result.
\item $\mathcal{O}_{\mathrm{Relay}}(\id_\ap,cm,\langle x\rangle)$: the honest AP forwards the record $\langle x\rangle$ over its authenticated backhaul if it attested $cm$ for the sending device within $T_{\pol}$ (lines~13 and~26), and drops it otherwise.
\item $\mathcal{O}_{\mathrm{Query}}(\id_\psd,m,\pi)$ and $\mathcal{O}_{\mathrm{HB}}(\id_\psd,hb_i)$: the honest PSD $\id_\psd$ runs $\verifyquery$ or $\hbverify$ on a record received through $\mathcal{O}_{\mathrm{Relay}}$ and returns the result.
\item $\mathcal{O}_{\mathrm{Reg}}(site,\ch,a,c,r^0)$: the PSDs run $\registerpu$ (used in the PU privacy game).
\end{itemize}
Certificates are issued to honest APs at setup only, so $\mathcal{A}$ cannot obtain an AP certificate. Where a game gives $\mathcal{A}$ the state of the PSDs, it receives the tables $\mathcal{T}[\cdot]$, the stored grants, and the PU records, but not $K$ or $\sk'_\ci$. From the APs, $\mathcal{A}$ receives what they sign or forward, namely the PoLs, the commitments they are asked to attest, and the relayed records with their timing, but not their signing keys or their link-layer associations, since an AP that colludes with a PSD is outside the model (Section~\ref{subsec:threatmodel}).

The four goals of Section~\ref{subsec:securitygoals} are formalized as follows. In every game, $\mathcal{A}$ controls all SUs, chooses their inputs, and sees every message on the network; honest APs, PSDs, and the CI follow the protocol.

\begin{appdef}[Location assurance]\label{def:locassure}\normalfont
$\mathcal{A}$ interacts with the honest APs and PSDs through the oracles above and wins if some PSD accepts, in $\verifyquery$ or $\hbverify$, a message whose PoL names an AP identity $\id_\ap$ and epoch $\tw$ such that (i) no certificate on $\id_\ap$ was issued by the CI, or (ii) the AP $\id_\ap$ never ran $\polgen$ with $\accept(\tw)=1$ on the commitment $cm$ that the PSD opens from the message, with a device at measured distance at most $\Delta_\ap-e_\ap$, or (iii) the message was not relayed by $\id_\ap$ for the device to which $\id_\ap$ attested $cm$. $\sparq$ provides location assurance if every QPT $\mathcal{A}$ wins with probability $\mathsf{negl}(\lambda)$.
\end{appdef}

\begin{appdef}[$k$-bounded querying]\label{def:kbounded}\normalfont
$\mathcal{A}$ obtains $n_c$ credentials from the CI and interacts with the honest APs and PSDs as above. $\mathcal{A}$ wins if, for some epoch $\tw$, the PSDs together accept more than $n_c k$ queries whose proofs are bound to $\tw$. $\sparq$ provides $k$-bounded querying if every QPT $\mathcal{A}$ wins with probability $\mathsf{negl}(\lambda)$.
\end{appdef}

\begin{appdef}[SU anonymity and unlinkability]\label{def:anonymity}\normalfont
$\mathcal{A}$ controls the network and is given the state of all PSDs and the outputs of the APs as described above. $\mathcal{A}$ names two honest SUs $\su_0,\su_1$ holding credentials with the same disclosed attributes $A_D$, an epoch $\tw$, an AP, and a channel set $\mathcal{C}$. $\mathcal{A}$ may obtain, from each of $\su_0$ and $\su_1$, complete transcripts (PoL request, query, heartbeats, relinquish) in any epoch, with at most $k-1$ of them in $\tw$. The challenger draws $b\asrandom\{0,1\}$ and runs one complete transcript of $\su_b$ in $\tw$ under the chosen AP with $\mathcal{C}$ and the same timing for either candidate, using an index $j$ that $\su_b$ has not used in $\tw$. $\mathcal{A}$ outputs $b'$ and wins if $b'=b$. $\sparq$ provides SU anonymity and unlinkability if $\left|\Pr[b'=b]-\tfrac12\right|\le\mathsf{negl}(\lambda)$ for every QPT $\mathcal{A}$.
\end{appdef}

The transcripts $\mathcal{A}$ requests in other epochs and at other indices make the definition cover unlinkability: $\mathcal{A}$ holds past activity of both candidates and still cannot tell which of them produced the challenge. The condition on $A_D$, the AP, and the timing fixes the leakage of Section~\ref{subsec:threatmodel}, and within one grant the heartbeats are linked by $gid$ by design. Against the AP alone the goal is different and weaker: the AP knows the link-layer identity of the device it serves, and $\sparq$ guarantees only that its view, the commitments $cm$ and $cm_i$ and the relay timing, reveals nothing about the SU's credential, tag, or grant. This is shown with the main claim in Appendix~\ref{app:anon}.

\begin{appdef}[PU location privacy]\label{def:puprivacy}\normalfont
\looseness-1 Let $M_K$ be the mechanism that maps a PU center $c$ with site identifier $site$ and radius class $\bar r$ to the released center $c'$ of $\registerpu$. $\sparq$ provides $(\varepsilon,\delta)$-PU location privacy if (i) $M_K$ is $(\varepsilon,\delta)$-geo-indistinguishable (Definition~\ref{def:geo}) against every QPT $\mathcal{A}$ that does not hold $K$, up to an additive $\mathsf{negl}(\lambda)$, and (ii) the bound holds for the joint view of $\mathcal{A}$ over any number of queries, heartbeats, channels, and PSDs, with no dependence on that number.
\end{appdef}

\subsection{Proof of Lemma~\ref{lem:geo}}\label{app:lemma}
\noindent\textit{Part (i): safety.}
$\sampleshift$ returns a shift of length $\ell\le R$, and $\registerpu$ sets $r_{v,j}=\bar r_j+R$ with $\bar r_j\ge r^0_j$. For any $x$ with $|x-c_j|\le r^0_j$, the triangle inequality gives $|x-c'_j|\le |x-c_j|+|\Delta_j|\le r^0_j+R\le r_{v,j}$. For an SU at $y$ with $|y-loc_\ap|\le\Delta_\ap$, the distance from $y$ to the true disk is at least $|loc_\ap-c'_j|-r_{v,j}-\Delta_\ap=d_j$, again by the triangle inequality; since $h$ is increasing, the power $h(d_j)$ is at most the power the true record would permit. An attested device has measured distance at most $\Delta_\ap-e_\ap$ (line~7 of Algorithm~\ref{Alg:sparq}), so its true distance is within $\Delta_\ap$ and the bound applies.

\noindent\textit{Part (ii): the sampled shift and the exact $\delta$.}
Lines~1 to~6 of Algorithm~\ref{Alg:PUprivacy} derive independent uniform variables $u_1,u_2,\dots\in(0,1]$ from the seed. For a pair $(u_a,u_b)$, the variable $-\ln u_a/\varepsilon$ is exponential with rate $\varepsilon$, and the sum of two independent such variables has the gamma density $g(\ell)=\varepsilon^2\ell e^{-\varepsilon\ell}$ on $\ell\ge0$. The planar Laplace distribution of parameter $\varepsilon$ has density $f(\Delta)=\frac{\varepsilon^2}{2\pi}e^{-\varepsilon|\Delta|}$ on $\mathbb{R}^2$; in polar coordinates, its radial marginal is $2\pi\ell f(\ell)=g(\ell)$, and its angle is uniform and independent of the radius~\cite{andres2013geo}. Line~5 draws the angle uniformly, so without line~4 the shift $\Delta$ is planar Laplace. Line~4 rejects pairs with $\ell>R$ and takes the next pair, which conditions the draw on $|\Delta|\le R$. The conditional density is
\begin{align*}
f_R(\Delta)&=\frac{f(\Delta)}{p_R}\ \text{ for }|\Delta|\le R,\qquad f_R(\Delta)=0\ \text{ otherwise},\\
p_R&=\Pr[|\Delta|\le R]=\int_0^R g(\ell)\,d\ell=1-\Lambda(R),
\end{align*}
with $\Lambda(x)=e^{-\varepsilon x}(1+\varepsilon x)$, by integrating $g$ by parts.

Fix $c_1,c_2\in\mathbb{R}^2$ with $|c_1-c_2|=d<R$ and a measurable $S\subseteq\mathbb{R}^2$, and let $M(c)=c+\Delta$ with $\Delta\sim f_R$. Then
\begin{align*}
\Pr[M(c_1)\in S]&=\int_S f_R(z-c_1)\,dz\\
&=\int_{S\cap B_1\cap B_2} f_R(z-c_1)\,dz\\
&\quad+\int_{S\cap B_1\setminus B_2} f_R(z-c_1)\,dz,
\end{align*}
where $B_i=\{z:|z-c_i|\le R\}$. On $B_1\cap B_2$ both densities are positive and, since $\big||z-c_1|-|z-c_2|\big|\le d$,
\[
\frac{f_R(z-c_1)}{f_R(z-c_2)}=e^{-\varepsilon(|z-c_1|-|z-c_2|)}\le e^{\varepsilon d}.
\]
Hence the first integral is at most $e^{\varepsilon d}\Pr[M(c_2)\in S]$. For the second, $z\in B_1\setminus B_2$ means $|z-c_2|>R$, so $|z-c_1|>R-d$, and the integral is at most
\begin{align*}
\Pr[R-d<|\Delta|\le R]&=\frac{1}{p_R}\int_{R-d}^{R}g(\ell)\,d\ell\\
&=\frac{\Lambda(R-d)-\Lambda(R)}{1-\Lambda(R)}=\delta(d).
\end{align*}
Adding the two parts gives $\Pr[M(c_1)\in S]\le e^{\varepsilon d}\Pr[M(c_2)\in S]+\delta(d)$, which is Lemma~\ref{lem:geo}(ii) with $\delta(d)$ as in~\eqref{eq:delta}. The bound is attained up to the factor $e^{\varepsilon d}$ by $S=B_1\setminus B_2$, so $\delta(d)$ cannot be lowered for this mechanism without changing $R$. With $\varepsilon=6\,\mathrm{km}^{-1}$ and $R=1.5\,\mathrm{km}$: $\Lambda(1.5)=1.234\times10^{-3}$, $\Lambda(1.4)=2.114\times10^{-3}$, and $\Lambda(1.0)=1.735\times10^{-2}$, giving $\delta(0.1)=8.8\times10^{-4}$ and $\delta(0.5)=1.6\times10^{-2}$.

\noindent\textit{Part (iii): the view is a post-processing of the releases.}
\looseness-1 $\respond$ (lines~11 to~16 of Algorithm~\ref{Alg:PUprivacy}) reads only $(loc_\ap,\Delta_\ap,\ch,class)$ and the stored $(c'_j,r_{v,j},a_j,\ch_j)$. The first four values are chosen by $\mathcal{A}$ through the AP it names and the query it sends, and the records are written only by $\registerpu$. Every query and heartbeat therefore returns a deterministic function of $\mathcal{A}$'s input and of the records, so the whole view is $\phi(\text{records},\text{inputs})$ for a function $\phi$ that $\mathcal{A}$ could evaluate itself given the records. By the post-processing property of geo-indistinguishability, for every $\phi$ the bound of part~(ii) holds for $\phi(M(c_1),\cdot)$ against $\phi(M(c_2),\cdot)$ with the same $(\varepsilon,\delta)$, and the number of evaluations of $\phi$ does not enter the bound.

The seed $F_K(site\|\bar r)$ omits the channel and the PSD identity, and all PSDs hold the same $K$ (Section~\ref{subsec:threatmodel}), so every record of a site, on every channel and at every PSD, carries the same shift. The center of a record is fixed at registration. An update to the channel or the activity flag reruns $\registerpu$ with the same site, center, and radius class, which derives the same seed and republishes the same release. A new radius class derives a new seed and hence an independent release, and a site whose center changes is registered under a new identifier, which also yields an independent release. For $u$ such independent releases of one site, standard composition gives $(u\varepsilon,u\delta)$ on the joint release, and $u$ is bounded by the number of records the operators register, not by the number of queries.

\subsection{Proof of Theorem~\ref{thm:main} (i): Location Assurance}\label{app:locassure}
\looseness-1 Let $\mathcal{A}$ be an adversary against Definition~\ref{def:locassure} with success probability $\epsilon_1$, and let $n_\ap$ be the number of honest certified APs. Over a winning run, define $E_1$: the accepted PoL carries a certificate $cert_\ap$ on $(\id_\ap,\pk_\ap,loc_\ap,\Delta_\ap,val_\ap)$ never output by the CI; $E_2$: $\neg E_1$, and the PoL signature $\sigma$ verifies under $\pk_\ap$ on the message $\mu=\texttt{"PoL"}\|\id_\ap\|\tw\|t\|n\|cm$ reconstructed by the PSD, but $\id_\ap$ never signed $\mu$; and $E_3$: $\neg E_1\wedge\neg E_2$. Since $\epsilon_1\le\Pr[E_1]+\Pr[E_2]+\Pr[E_3]$, we bound each.

\noindent\textit{Bounding $\Pr[E_1]$.}
$\mathcal{B}_1$ receives an EUF-CMA challenge key $pk^\star$ and sets $\pk'_\ci=pk^\star$. It generates all other keys itself, certifies the honest APs at setup with its signing oracle, and runs every other oracle honestly. When $\mathcal{A}$ causes a PSD to accept a PoL in $E_1$, $\mathcal{B}_1$ outputs the certificate as a forgery on a message never queried. Hence $\Pr[E_1]\le\mathsf{Adv}^{\mathrm{EUF\text{-}CMA}}_{\mathcal{B}_1}(\lambda)$.

\noindent\textit{Bounding $\Pr[E_2]$.}
$\mathcal{B}_2$ receives $pk^\star$, guesses an index $i^\star\in\{1,\dots,n_\ap\}$, and sets $\pk_{\ap_{i^\star}}=pk^\star$; it generates the other AP keys and all other keys itself. It answers $\mathcal{O}_{\mathrm{PoL}}$ for $\ap_{i^\star}$ by running lines~5 to~8 honestly and obtaining $\sigma$ from its signing oracle on $\mu$, and signs for the other APs itself. When $\mathcal{A}$ causes an acceptance in $E_2$ with $\id_\ap=\ap_{i^\star}$, $\mathcal{B}_2$ outputs $(\mu,\sigma)$, which is a valid forgery since the AP never signed $\mu$. The guess is correct with probability $1/n_\ap$ independently of $\mathcal{A}$'s view, so $\Pr[E_2]\le n_\ap\,\mathsf{Adv}^{\mathrm{EUF\text{-}CMA}}_{\mathcal{B}_2}(\lambda)$.

\noindent\textit{Bounding $\Pr[E_3]$.}
In $E_3$, $cert_\ap$ is genuine, so $\id_\ap$ is honest with the certified $(loc_\ap,\Delta_\ap)$, and $\id_\ap$ signed $\mu$. The AP signs only inside $\polgen$, after $\accept(\tw)=1$ (line~5) and after $\range(n)$ returned $d\le\Delta_\ap-e_\ap$ (lines~6 and~7). Under the ranging assumption, $d$ is the true distance of the device that took part in the exchange bound to the nonce $n$, up to $e_\ap$, so that device was within $\Delta_\ap$. The signed message fixes $cm$, which the AP keeps for that device (line~8). The PSD verifies the PoL against the commitment it opens itself, $H(tag\|r)$ in line~15 for a query and $H(gid\|v_i\|r_i)$ in line~29 for a heartbeat. If the pair the PSD hashes differs from the pair the ranged device committed to, two distinct inputs of $H$ have the same output $cm$; $\mathcal{C}$ runs $\mathcal{A}$ and the honest parties, records both inputs, and outputs them as a collision, so this sub-event has probability at most $\mathsf{Adv}^{\mathrm{CR}}_{\mathcal{C}}(\lambda)$. Otherwise, the ranged device committed to exactly the $tag$, or to the chain value $v_i$ of the grant $gid$, in the accepted message, so condition (ii) of Definition~\ref{def:locassure} fails. Condition (iii) fails as well: the honest AP forwards a record only if it attested the commitment the record carries for the sending device (lines~13 and~26), and the PSD accepts a record only over the authenticated backhaul of the AP named in the PoL (lines~14 and~30). An AP that relayed for another device would violate the honest-AP assumption, and a record from another sender is rejected. Hence $E_3$ contradicts the winning condition, $\Pr[E_3]\le\mathsf{Adv}^{\mathrm{CR}}_{\mathcal{C}}(\lambda)$, and
\[
\epsilon_1\le(1+n_\ap)\,\mathsf{Adv}^{\mathrm{EUF\text{-}CMA}}(\lambda)+\mathsf{Adv}^{\mathrm{CR}}_{\mathcal{C}}(\lambda).
\]

\noindent\textit{Freshness and transfer.}
A PoL obtained by a device inside the disk and presented twice yields the same $tag$ both times, and line~16 rejects the second query. A PoL presented with a different opening is the collision case above, and a PoL handed to another device cannot be used by it, since the AP relays only for the device it attested. The timestamp $t$ and the window $T_\pol$ in $\pol.\verify$ bound the delay between ranging and verification, and the heartbeat PoLs (line~25, with lines~29 and~30 pinning the epoch and the AP) renew the attestation every $T_\hb$ for the lifetime of a grant; the limit of two PoLs per device per $T_\hb$ (line~5) leaves room for one heartbeat and one renewal query per minute. What remains is a device outside the disk that uses a cooperating device inside the disk to perform the ranging exchange and to relay its entire session. This is a relay attack on the ranging procedure, which Section~\ref{subsec:threatmodel} places out of scope and which distance-bounding techniques address at the physical layer.

\subsection{Proof of Theorem~\ref{thm:main} (ii): $k$-Bounded Querying}\label{app:kbounded}
Let $\mathcal{A}$ obtain $n_c$ credentials through $\mathcal{O}_{\mathrm{Issue}}$ with hidden tag secrets $s_1,\dots,s_{n_c}\in\{0,1\}^N$, each committed by $\mathcal{A}$ during issuance and proven binary. Suppose that in epoch $\tw$ the PSDs accept $n_q\ge n_c k+1$ queries bound to $\tw$. We show that this implies a PQ-AC forgery.

\noindent\textit{Step 1: accepted queries have distinct tags.}
Each accepted query passed line~14, so it was verified by the PSD $\owner(tag)$, a deterministic function of $tag$; two queries with the same tag are therefore verified by the same PSD. That PSD rejects a tag already present in $\mathcal{T}[\tw]$ (line~16) and inserts it on acceptance (line~18), and the check and the insertion are one atomic operation on $\mathcal{T}[\tw]$, so of two queries with the same tag at most one is accepted, also under concurrency. The $n_q$ accepted queries thus carry $n_q$ distinct tags in $\mathbb{Z}_p^{m_t}$, each with a proof $\pi$ that passed line~17 for the statement $(A_D,\mathcal{R}_{\sparq},m)$, with the epoch $\tw$ inside $m$ and inside $\mathcal{R}_{tag}$ through $\mathbf{D}_{\tw,j}$.

\noindent\textit{Step 2: extraction.}
By knowledge soundness of the PQ-AC, there is an extractor that, given $\mathcal{A}$ and an accepting proof, outputs a witness $(\cred,s,b,\mathbf{e},\mathbf{c})$ such that $\cred$ is a credential on $(\pk_\su,A,s)$ with disclosed $A_D$ and $exp\ge\tw$, and $(s,b,\mathbf{e},\mathbf{c},tag)$ satisfies~\eqref{eq:rtag} with $b\in\{0,1\}^k$, $\sum_jb_j=1$, $\mathbf{e}\in\{0,\dots,\frac{q}{p}-1\}^{m_t}$, and $\mathbf{c}\in\{0,\dots,N\}^{m_t}$, except with probability $\mathsf{Adv}^{\mathrm{PQAC\text{-}uf}}(\lambda)$ per proof; if the extracted $\cred$ was never issued by the CI, the proof itself is a forgery. $\mathcal{B}$ runs the extractor on each of the $n_q$ proofs, and a union bound gives the polynomial factor $n_q$. With all extractions successful, each accepted query $i$ is assigned a pair $(s^{(i)},j^{(i)})$, where $s^{(i)}\in\{s_1,\dots,s_{n_c}\}$ because the CI issued credentials only on those secrets, and $j^{(i)}$ is the unique index with $b_{j^{(i)}}=1$.

\noindent\textit{Step 3: pigeonhole and uniqueness of rounding.}
There are at most $n_c k$ distinct pairs and $n_q\ge n_c k+1$ queries, so two accepted queries $i\ne i'$ share $(s,j)$. For this pair, $\mathbf{x}=\mathbf{D}_{\tw,j}s\bmod q$ is one fixed vector in $\{0,\dots,q-1\}^{m_t}$. Equation~\eqref{eq:rtag} states $\mathbf{D}_{\tw,j}s=\frac{q}{p}tag+\mathbf{e}+q\mathbf{c}$ over the integers with $tag\in\{0,\dots,p-1\}^{m_t}$. Reducing modulo $q$ gives $\mathbf{x}=\frac{q}{p}tag+\mathbf{e}\bmod q$, and since $0\le\frac{q}{p}tag_i+e_i\le q-1$, the equation holds over the integers coordinate-wise, so $tag_i=\lfloor x_i/(q/p)\rfloor$ and $e_i=x_i\bmod\frac{q}{p}$ are determined by $\mathbf{x}$. Hence queries $i$ and $i'$ carry the same tag, contradicting Step~1. Therefore at least one extraction failed, and
\[
\Pr[\mathcal{A}\text{ wins}]\le n_q\,\mathsf{Adv}^{\mathrm{PQAC\text{-}uf}}_{\mathcal{B}}(\lambda);
\]
the factor $n_q$ is absorbed in the statement of Theorem~\ref{thm:main} by taking $\mathcal{B}$ to be the reduction that picks the failing proof at random.

\noindent\textit{Remarks.}
The argument uses only that the tag is a function of $(s,\tw,j)$ and that the proof forces $j\in\{1,\dots,k\}$; it does not use LWR, which enters only in clause~(iii). A query for the next epoch accepted during the last $W$ of the current one is bound to the next epoch through $\mathbf{D}_{\tw',j}$ and is counted there. A query replayed verbatim carries its original tag and is rejected. Credentials held by $n_c$ colluding SUs yield at most $n_c k$ accepted queries per epoch: the bound is additive and cannot be amplified by pooling.

\subsection{Proof of Theorem~\ref{thm:main} (iii): SU Anonymity and Unlinkability}\label{app:anon}
\looseness-1 Let $\mathcal{A}$ be an adversary against Definition~\ref{def:anonymity}. We define a sequence of games, where $\Pr_i$ denotes a probability in game $\mathsf{G}_i$.

\noindent$\mathsf{G}_0$: the game of Definition~\ref{def:anonymity}. The challenger holds $\sk_{\su_0},\cred_{\su_0},s_0$ and $\sk_{\su_1},\cred_{\su_1},s_1$, answers transcript requests for either SU by running Steps~1, 3, 5, and~7 of Algorithm~\ref{Alg:sparq} with $\mathcal{A}$ acting as the PSD and receiving the APs' signed outputs and relayed records, and produces the challenge transcript for $\su_b$ at an index $j^\star$ unused by $\su_b$ in $\tw$.

\noindent$\mathsf{G}_1$: as $\mathsf{G}_0$, except that in every transcript of $\su_b$ (challenge and requested), the proof $\pi$ of line~12 is produced by the zero-knowledge simulator of the PQ-AC on input $(\pk_\ci,A_D,\mathcal{R}_{\sparq},m)$ instead of $\credprove$. The simulator programs the random oracle used by the proof system, which is the standard simulation for the showing proofs of~\cite{argo2024practical}. A distinguisher between $\mathsf{G}_0$ and $\mathsf{G}_1$ yields, by a hybrid over the $Q_s$ simulated proofs, a distinguisher $\mathcal{B}$ between real and simulated showings with $|\Pr_0[b'=b]-\Pr_1[b'=b]|\le Q_s\,\mathsf{Adv}^{\mathrm{ZK}}_{\mathcal{B}}(\lambda)$. After this step, no computation in the transcripts of $\su_b$ uses $\sk_{\su_b}$ or $\cred_{\su_b}$.

\noindent$\mathsf{G}_2$: as $\mathsf{G}_1$, except that every tag of $\su_b$, in the challenge and in all requested transcripts over all epochs, is replaced by a uniform vector in $\mathbb{Z}_p^{m_t}$. Let $(\tw_1,j_1),\dots,(\tw_Q,j_Q)$ be the epoch and index pairs at which transcripts of $\su_b$ are produced; they are distinct because line~1 marks each index as used and the challenge uses an unused index. $\mathcal{C}$ receives an LWR instance $\{(\mathbf{D}_i,\mathbf{t}_i)\}_{i\le Q}$ with $\mathbf{D}_i\asrandom\mathbb{Z}_q^{m_t\times N}$ and either $\mathbf{t}_i=\lfloor\mathbf{D}_is\rfloor_p$ for a binary $s$ or $\mathbf{t}_i$ uniform. It programs $H_{\mathbf{D}}(\tw_i\|j_i):=\mathbf{D}_i$, which is undetectable since these are fresh uniform matrices (if $\mathcal{A}$ queried $H_{\mathbf{D}}$ on $\tw_i\|j_i$ earlier, $\mathcal{C}$ assigns the pair to that query, or aborts with probability at most $Q_HQ\,2^{-\lambda}$ under lazy sampling), uses $\mathbf{t}_i$ as the tag of the $i$-th transcript, and otherwise runs $\mathsf{G}_1$, which no longer needs $s_b$. If the $\mathbf{t}_i$ are rounded products, $\mathcal{C}$ runs $\mathsf{G}_1$; if they are uniform, it runs $\mathsf{G}_2$. Hence $|\Pr_1[b'=b]-\Pr_2[b'=b]|\le\mathsf{Adv}^{\mathrm{LWR}}_{\mathcal{C}}(\lambda)$ with $Q$ samples, at most $k$ times the number of epochs in the credential lifetime.

\noindent\textit{Analysis of $\mathsf{G}_2$.}
The challenge transcript consists of: $(cm,\tw)$ with $cm=H(tag\|r)$, $tag$ uniform, and $r$ fresh; the PoL, signed by the honest AP on $cm$; $m=(\id_\psd,\tw,\pol,tag,r,A_D,\mathcal{C},v_0)$ with $\id_\psd=\owner(tag)$ a function of the uniform tag and $v_0=H^{n_\hb}(g)$ for fresh $g$; a simulated $\pi$; heartbeats $(gid,i,v_i,r_i,\pol_i)$ with $v_i$ on the chain of $g$, fresh $r_i$, and $\pol_i$ signed by the AP on $cm_i=H(gid\|v_i\|r_i)$; the relinquish value; and the relay timing, which is the same for both candidates by definition. $A_D$, the AP, and $\mathcal{C}$ are also the same for $\su_0$ and $\su_1$. None of these values depends on $b$, so the challenge transcript is distributed identically for $b=0$ and $b=1$; the requested transcripts of $\su_b$ are likewise independent of $b$, and those of $\su_{1-b}$ are produced honestly and are the same in both cases given $b$. Hence $\Pr_2[b'=b]=\tfrac12$.

\noindent\textit{Symmetry.}
Applying the two hops to $\su_{1-b}$ as well, so that the final game is symmetric in both SUs, costs the same two terms again and gives the factor~2 of Theorem~\ref{thm:main}:
\[
\left|\Pr_0[b'=b]-\tfrac12\right|\le 2\big(Q_s\,\mathsf{Adv}^{\mathrm{ZK}}_{\mathcal{B}}(\lambda)+\mathsf{Adv}^{\mathrm{LWR}}_{\mathcal{C}}(\lambda)\big)+\mathsf{negl}(\lambda),
\]
where the negligible term collects the oracle-programming abort and the factor $Q_s$ is absorbed into $\mathsf{Adv}^{\mathrm{ZK}}$ in the statement of the theorem.

\noindent\textit{The AP's view.}
The AP receives from $\su_b$ only the envelopes $(cm,\langle m,\pi\rangle)$ and $(cm_i,\langle hb_i\rangle)$ and the ranging exchanges, where the records $\langle\cdot\rangle$ are TLS ciphertext to the PSD. In $\mathsf{G}_2$, $cm=H(tag\|r)$ and $cm_i=H(gid\|v_i\|r_i)$ with fresh $r,r_i$ are uniform in the random oracle model and independent of the tag, the credential, and the grant. Hence an AP that does not collude with a PSD learns nothing about the SU's spectrum activity beyond the link-layer identity it serves and the timing of the exchanges, which is the AP leakage stated in Section~\ref{subsec:threatmodel}.

\noindent\textit{What the bound covers.}
The bound holds against a curious PSD together with the network and the APs' outputs, and it covers unlinkability of one SU's queries across epochs and indices, since $\mathcal{A}$ receives transcripts of both candidates there. The leakage the definition fixes ($A_D$, the AP, the channel set, the epoch, the timing, and the link between a grant's heartbeats through $gid$) is the leakage listed in Section~\ref{subsec:threatmodel}. The anonymity set of a query is therefore the set of SUs of the same class under the same AP in the epoch, and an adversary that controls the only other SU under an AP identifies the remaining one.

\subsection{Proof of Theorem~\ref{thm:main} (iv): PU Location Privacy}\label{app:puproof}
$M_K$ replaces the uniform seed of $M$ by $seed=F_K(site\|\bar r)$ and derives $u_i$ from $H(seed\|i)$. Consider an adversary $\mathcal{A}$ without $K$ that interacts with $\mathcal{O}_{\mathrm{Reg}}$, $\mathcal{O}_{\mathrm{Query}}$, and $\mathcal{O}_{\mathrm{HB}}$ and outputs a bit. Let $\mathsf{G}_0$ be the real game and $\mathsf{G}_1$ the game in which $F_K$ is replaced by a random function $F$. A distinguisher between them is a PRF distinguisher $\mathcal{B}$ that answers every registration by querying its function oracle on $site\|\bar r$, so $|\Pr_{\mathsf{G}_0}[\mathcal{A}=1]-\Pr_{\mathsf{G}_1}[\mathcal{A}=1]|\le\mathsf{Adv}^{\mathrm{PRF}}_{\mathcal{B}}(\lambda)$. In $\mathsf{G}_1$, distinct inputs give independent uniform seeds, and $H(seed\|i)$ for a uniform seed is uniform and independent across $i$ in the random oracle model, since $\mathcal{A}$ never sees $seed$ and can hit it only by guessing, with probability at most $Q_H2^{-\lambda}$ over $Q_H$ oracle queries. Hence, in $\mathsf{G}_1$, every registration under a new pair $(site,\bar r)$ releases $c'=M(c)$ for the mechanism $M$ of Lemma~\ref{lem:geo}, and a registration under a repeated pair, whose center is fixed, republishes the same $c'$. For any event $E$ on $\mathcal{A}$'s view that depends on the record of one site,
\[
\Pr[E\mid c_1]\le e^{\varepsilon d}\Pr[E\mid c_2]+\delta(d)+\mathsf{Adv}^{\mathrm{PRF}}_{\mathcal{B}}(\lambda)+Q_H2^{-\lambda},
\]
which is part~(i) of Definition~\ref{def:puprivacy}. Part~(ii) is Lemma~\ref{lem:geo}(iii), and Lemma~\ref{lem:geo}(i) shows that the release never permits a transmission the true record would forbid. The utility cost of the release is quantified in Section~\ref{sec:performance}.

\subsection{Grant Continuity and Scope}\label{app:grant}
Theorem~\ref{thm:main} covers the four goals of Section~\ref{subsec:securitygoals}, and the heartbeat chain adds a property that is implied but worth stating. A heartbeat is accepted only if its counter lies in $(i_{\mathrm{last}},n_\hb]$ (line~27) and $H^{\,i-i_{\mathrm{last}}}(v_i)=v_{\mathrm{last}}$ (line~28), so extending or releasing a grant requires a preimage of the last accepted chain value under $H$, which only the holder of $g$ can produce, and a replayed heartbeat fails the counter check. Each heartbeat must carry a fresh PoL for the epoch stored with the grant (lines~22 and~29) from the AP of the grant (line~30), so an SU cannot keep a grant alive after leaving the disk. A grant obtained up to $W$ before its epoch needs at most $(\tw+W)/T_\hb=n_\hb$ chain values. Transmission is permitted from receipt of the grant until the deadline $t_{\mathrm{tx}}$ returned with it (line~23), which each accepted heartbeat extends (line~33) and which never exceeds $t_{\mathrm{exp}}$.

The guarantees are conditional on the ranging assumption and exclude the attacks that Section~\ref{subsec:threatmodel} places out of scope: relay and physical-layer attacks on ranging, collusion between an AP and a PSD, traffic analysis at the AP, and inference from the timing of PU activity. The $k$ bound is per credential: a coalition of $n_c$ credentials is limited to $n_c k$ queries per epoch, not fewer, and a stolen credential grants its $k$ queries per epoch until it expires, so the CI bounds this exposure through the credential lifetime it sets in $exp$.

\subsection{LWR Parameter Estimate}\label{app:lwr}
The tag parameters of Table~\ref{tab:notation} are $N=1024$, $q=2^{13}$, $p=2^{10}$, and $m_t=32$, with a uniformly random binary secret $s\in\{0,1\}^N$. The estimate of Section~\ref{subsec:Configuration} treats each tag coordinate as an LWE sample whose error is the rounding term, uniform on $\{0,\dots,q/p-1\}$ with variance $((q/p)^2-1)/12$, and gives the adversary an unbounded number of samples, since every epoch and index yields fresh rows of $\mathbf{D}$ under the same secret; the estimate therefore depends neither on $m_t$ nor on the credential lifetime. Attack costs are computed in the core-SVP model~\cite{alkim2016post}: a BKZ reduction with block size $\beta$ costs $2^{0.292\beta}$ classically and $2^{0.265\beta}$ quantumly, with no polynomial factors. The primal attack embeds the instance as a unique-SVP problem in a lattice of dimension $N+m+1$ for $m$ samples, with the secret coordinates scaled to account for their binary distribution, and finds the smallest $\beta$ for which the projected secret vector is detected under the Gaussian heuristic. The dual attack finds the smallest $\beta$ for which a short dual vector distinguishes the rounded products from uniform. Minimizing over $m$ gives $\beta=799$ for the primal attack, i.e., $233$ bits classical and $212$ bits quantum, and about $324$ bits for the dual attack, so the primal attack sets the security level. The estimator script and its output are available from the authors.

\bibliographystyle{IEEEtran}
\bibliography{SalehRef}


 




\vfill

\end{document}